\documentclass[
aps,
twocolumn,
 amsmath,amssymb,
 aps, physrev,
]{revtex4-2}

\usepackage{color}
\usepackage{graphicx} 
\usepackage{dcolumn} 
\usepackage{bm} 
\usepackage[percent]{overpic}

\begin{document}

\preprint{APS/123-QED}

\title{\textbf{Geometrical and Topological Properties of Disordered Ultradense Stealthy Hyperuniform Disk Packings} 
}

\author{Allen H. Chen}
 \affiliation{Department of Chemistry, Princeton University, Princeton, New Jersey, 08544}
 
\author{Salvatore Torquato}
 \email{Corresponding author: torquato@princeton.edu}
\affiliation{Department of Chemistry, Princeton University, Princeton, New Jersey, 08544}

\date{\today}

\begin{abstract}

Ultradense stealthy hyperuniform (SHU) sphere packings combine a structure factor that vanishes identically over an extended range of wave numbers around the origin with a minimum-separation constraint [J. Kim and S. Torquato, J. Chem. Phys. \textbf{163}, 024902 (2025)]. We investigate the nearest-neighbor void-space statistics and continuum percolation properties of 2D SHU disk packings at the largest numerically attained packing fraction $\phi_{\max}(\chi)$ for each stealthiness parameter $\chi$. The void nearest-neighbor probability density $H_V(r)$ exhibits an exact short-range form and a contact-associated cusp that weakens with increasing $\chi$. Additional features in the low-$\chi$ polycrystalline regime reveal heterogeneous local void geometries, while comparisons with rigorous two-point bounds highlight the importance of higher-order correlations. We construct a piecewise approximation for \(H_V(r)\) that reproduces its exact form within the impenetrable-core radius and uses an effective fitted cutoff distinct from the thermodynamic maximum-hole radius. Percolation is investigated by growing penetrable concentric shells (PCS) around impenetrable disk cores and measuring cumulative directional wrapping probabilities. At $\chi=0.0025$ and $0.10$, the finite-size median wrapping radii are nearly identical to the impenetrable-core radii, whereas higher-$\chi$ packings require finite penetrable shells. The directly measured $N=4000$ median wrapping radii exhibit a nonmonotonic dependence on $\chi$, decreasing to a minimum near $\chi=0.30$ before increasing at higher stealthiness. These estimated critical radii $r_c$ of the decorated disks are substantially smaller than those of standard SHU systems at low $\chi$. The critical volume fraction $\phi_c$ covered by the decorated disks also varies nonmonotonically, remaining nearly constant at higher $\chi$ despite decreasing core packing fractions, in contrast to its increasing trend in standard SHU systems. These void statistics and percolation thresholds provide geometric benchmarks to inform the design of SHU-based particulate composites with tailored void structure and connected functional phases.

\end{abstract}

\maketitle

\section{\label{sec:intro}Introduction}

Hyperuniformity \cite{Torquato2003, Torquato2018}, characterized by the anomalous suppression of large-scale density fluctuations, provides a robust framework to characterize and differentiate systems across the order-disorder spectrum. By generalizing traditional long-range order, this concept encompasses all structurally perfect crystals and quasicrystals, as well as exotic disordered systems. In $d$-dimensional Euclidean space $\mathbb{R}^d$, a many-particle system is defined as hyperuniform if the number variance $\sigma_{N}^{2}(R) \equiv \langle N(R)^{2} \rangle - \langle N(R) \rangle^{2}$ of particles within a spherical observation window of radius $R$ grows more slowly than the window volume in the large-$R$ limit (i.e., slower than $R^d$). Equivalently, hyperuniformity is identified in Fourier space by a structure factor $S(\mathbf{k})$ that vanishes as the wavenumber approaches zero, i.e., $\lim_{\mathbf{k}\rightarrow 0}S(\mathbf{k})=0$.

A particularly exotic subset of these systems is the class of disordered \textit{stealthy} hyperuniform (SHU) point configurations \cite{Uche2004, Batten2008, Torquato2015_ensemble, Zhang2015_favored}. These systems are distinguished by a structure factor that vanishes across an entire range of wave numbers around the origin, i.e.,
\begin{equation}
S(\mathbf{k})=0 \quad \text{for} \quad 0 < k \leq K,
\label{eq:1}
\end{equation}
such that single-scattering events with scattering wave vector $0 < k \leq K$ are suppressed. Such configurations can be generated as classical ground states of isotropic, bounded, long-range pair potentials using the collective-coordinate optimization procedure \cite{Uche2004,Batten2008,Torquato2015_ensemble}. Numerically generated SHU states are structurally sensitive to several key factors, including the spatial dimension $d$, the number of particles $N$ within the fundamental cell, the cell geometry, the initial coordinates, the specific minimization algorithm, and the stealthiness parameter $\chi$ \cite{Torquato2015_ensemble, Batten2008, Kim2025}. Here, $\chi$ quantifies the relative fraction of constrained degrees of freedom, defining the size of the reciprocal-space exclusion zone $k \leq K$. For $d = 2, 3$, standard SHU ground states are typically highly degenerate, isotropic, and amorphous when $\chi < 1/2$, but undergo a structural phase transition to crystalline order above the threshold $\chi > 1/2$ \cite{Uche2004, Batten2008, Torquato2015_ensemble}. Thus, disordered SHU ground states combine statistical isotropy and the absence of Bragg peaks with the complete suppression of single scattering over a finite range of wave numbers, a property also exhibited by crystalline systems. An additional distinctive geometric property of disordered SHU systems is the \textit{bounded-hole} property, which precludes arbitrarily large particle-free spherical regions in the thermodynamic limit \cite{Zhang2017_holes,Ghosh2018}. Specifically, there exists a finite maximum-hole radius $r_{\mathrm{hole}}$ beyond which such holes cannot occur \cite{Ghosh2018}. This contrasts with conventional liquids and Poisson point processes, for which the distribution of hole sizes has unbounded support.

\begin{figure*}[t]
    \centering
    \includegraphics[width=\textwidth]{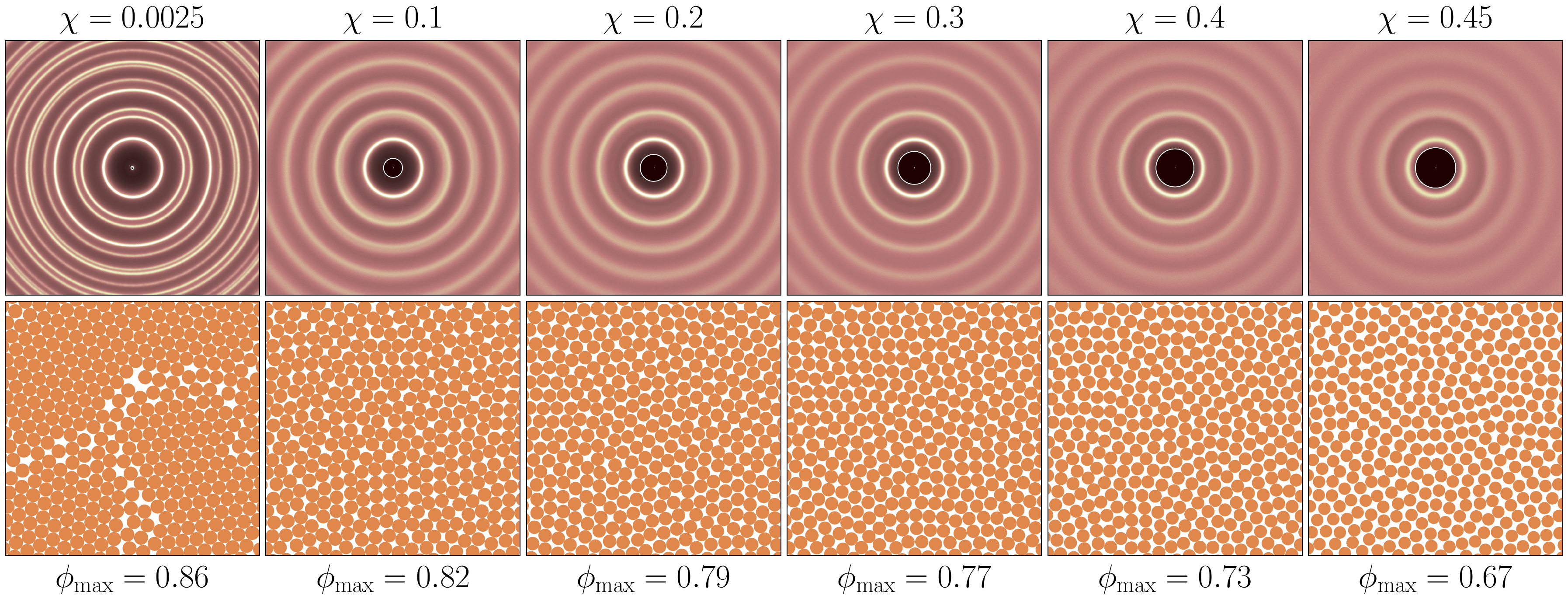}
    \caption{(Top row) Two-dimensional structure factors \(S(\mathbf{k})\) in Fourier space and (bottom row) representative configurations of ultradense stealthy hyperuniform disk packings with \(N=4000\) at selected stealthiness parameters \(\chi\), generated via the collective-coordinate optimization scheme described in Sec.~\ref{subsec:optimization}. The indicated maximum packing fractions \(\phi_{\max}\) are adopted from previous work (Table~\ref{table:phi_max}). Brighter colors indicate stronger scattering, and the superimposed white circles delineate the stealthy exclusion regions of radius \(K\).}
    \label{fig:S_k}
\end{figure*}

The combination of statistical isotropy and suppressed scattering over a finite range of wave numbers provides a structural basis for designing disordered media with tailored wave-propagation characteristics, without requiring crystalline periodicity. Suitably designed disordered SHU media have been shown to exhibit isotropic, complete photonic band gaps \cite{Man2013, Florescu2009}, complete wave transparency up to a critical wavenumber \cite{Leseur2016, Froufe2017, Torquato2021_nonlocal, Kim2023_layered}, high-quality-factor optical nanocavities \cite{Granchi2023}, enhanced wave absorption \cite{Bigourdan2019}, and novel phononic \cite{Gkantzounis2017} and acoustic \cite{RomeroGarcia2019} properties. Furthermore, they can yield highly efficient time-dependent diffusion spreadability \cite{Torquato2021_diffusion, Wang2022_spreadability, Yuan2026spreadability} and nearly maximal isotropic diffusion coefficients over a broad range of volume fractions \cite{Zhang2016_transport}.

Standard SHU configurations generated without an additional minimum-separation constraint can form large finite systems and exhibit desirable physical properties. However, the average maximum packing fraction obtained by decorating such configurations with nonoverlapping spheres vanishes in the thermodynamic limit \cite{Kim2025}. This limitation concerns the achievable packing fraction rather than the size of the SHU system, and high packing fractions are not required for applications such as hyperuniform networks and photonic band-gap materials. Nevertheless, higher packing fractions can benefit certain particulate composites; in the systems studied in \cite{Vanoni2025}, increasing packing fraction narrows the transparency interval while reducing the attenuation peak. To generate densely packed configurations while retaining stealthy hyperuniformity, Kim and Torquato introduced a class of \textit{ultradense} disordered SHU sphere packings \cite{Torquato2025_glasses,Kim2025}. By incorporating a short-range, soft-core repulsive potential into the collective-coordinate optimization scheme \cite{Torquato2015_ensemble,Kim2025}, they biased the ground-state search away from closely separated particle pairs. This modification enables the generation of disordered SHU packings at substantially higher packing fractions, reaching $\phi_{\max}=0.86$ in two dimensions and $\phi_{\max}=0.63$ in three dimensions \cite{Kim2025}.

Figure~\ref{fig:S_k} shows the structural evolution of two-dimensional ultradense SHU packings with increasing stealthiness parameter \(\chi\). As \(\chi\) increases, the stealthy exclusion region in Fourier space expands, while the diffraction rings become progressively weaker and more diffuse, reflecting reduced local structural order. Correspondingly, the real-space configurations evolve from predominantly polycrystalline arrangements at small \(\chi\) toward increasingly disordered structures at larger \(\chi\). The maximum numerically attained packing fraction \(\phi_{\max}\) also decreases with increasing \(\chi\) (Table~\ref{table:phi_max}).

The transport, geometrical, and topological properties of standard SHU two-phase systems without soft-core repulsion have been extensively investigated \cite{Zhang2016_transport}. More recent studies have explored the dynamical, optical, and transport properties of ultradense SHU packings \cite{Vanoni2025,Skolnick2026Phononic}. Kim and Torquato \cite{Kim2025} also recently characterized particle nearest-neighbor statistics and contacts in these packings, and qualitatively identified percolating contact networks at low stealthiness.

In the present study, we further characterize two-dimensional (2D) ultradense SHU disk packings by systematically measuring their void nearest-neighbor statistics and continuum percolation properties as functions of the stealthiness parameter $\chi$ and system size $N$. The percolation analysis focuses on configurations at the largest packing fractions $\phi_{\max}(\chi)$ obtained by the numerical optimization protocol.

The void nearest-neighbor probability density $H_V(r)$ and its associated complementary cumulative distribution function $E_V(r)$ characterize local void-space properties through the distribution of distances from arbitrary locations to their nearest particle centers \cite{Torquato1990_nn,Torquato2002}. Previously, Middlemas and Torquato analyzed nearest-neighbor functions for standard disordered SHU systems without soft-core repulsion \cite{Middlemas2020Nearest}. Here, we evaluate both $H_V(r)$ and $E_V(r)$ numerically for ultradense SHU packings, compare the results with rigorous theoretical bounds \cite{Torquato2002,Torquato1990_nn,Torquato2008}, and construct a piecewise analytical approximation for $H_V(r)$. The approximation incorporates the exact hard-core behavior and describes the overall numerical distribution using an effective support cutoff $r_{\max}^{\mathrm{fit}}$, determined through numerical fitting or a geometrically motivated restriction, as discussed in Sec.~\ref{sec:hv_approx}. Our analysis also reveals contact- and geometry-associated features in $H_V(r)$, including a cusp at the impenetrable-core radius and additional characteristic length scales in the low-$\chi$ polycrystalline regime.

\begin{figure}[t]
    \centering
    \includegraphics[width=\columnwidth]{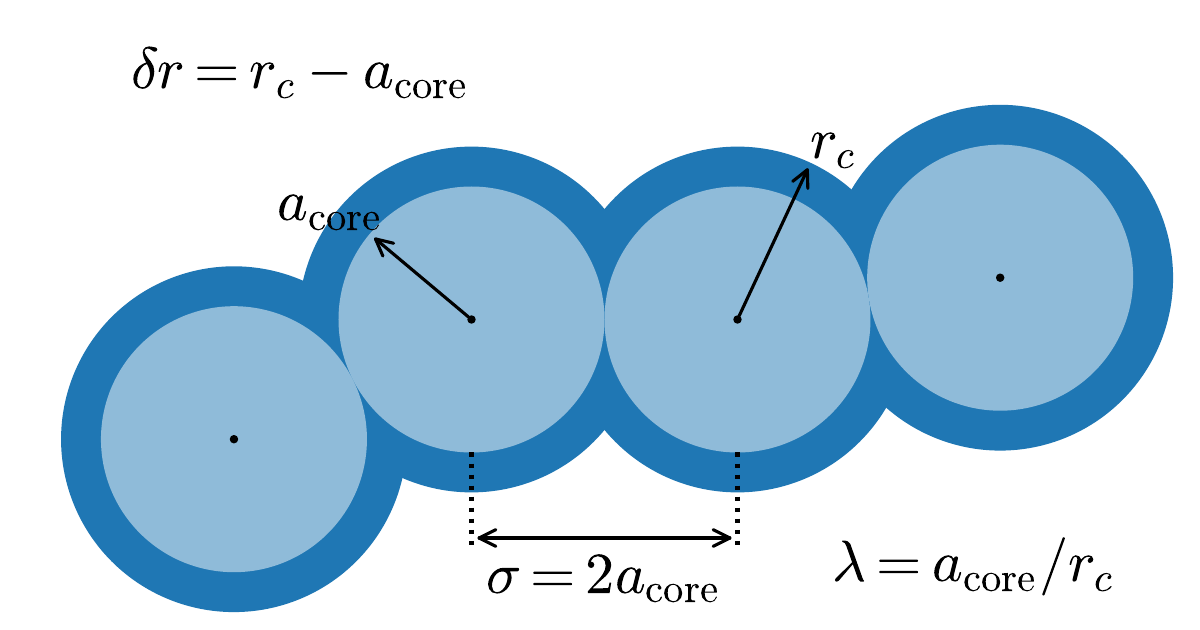}
    \caption{Schematic of the penetrable-concentric-shell (PCS) model, showing four contacting impenetrable disk cores of radius $a_{\mathrm{core}}=\sigma/2$ surrounded by overlapping penetrable shells of outer radius $r_c$. The shell thickness is $\delta r=r_c-a_{\mathrm{core}}$, and the impenetrability parameter is $\lambda=a_{\mathrm{core}}/r_c$.}
    \label{fig:cherry_pit}
\end{figure}

We also investigate continuum percolation in these ultradense SHU packings. Previous studies of standard SHU configurations examined percolation by decorating the particle centers with overlapping disks of increasing radius \cite{Zhang2016_transport}. For ultradense SHU packings, the nonoverlapping constituent disks can instead be regarded as impenetrable cores surrounded by growing penetrable shells, corresponding to the penetrable-concentric-shell (PCS) model \cite{Torquato1984,Torquato1985, Torquato1986,Lee1990}. Specifically, each impenetrable core has radius $a_{\mathrm{core}}=\sigma/2$, and the surrounding penetrable shell has thickness $\delta r = r_c-a_{\mathrm{core}}$ at the percolation threshold, where $r_c$ denotes the critical outer radius of the decorated disks (Fig.~\ref{fig:cherry_pit}), and the corresponding impenetrability parameter is $\lambda=a_{\mathrm{core}}/r_c$. The critical volume fraction $\phi_c$ is the fraction of the simulation cell covered by the union of the decorated disks at $r_c$, accounting for overlaps between penetrable shells.

Under periodic boundary conditions (PBC), wrapping occurs when a connected cluster winds around the simulation cell in at least one periodic direction. We determine the continuum percolation thresholds of 2D ultradense SHU packings using a distance-ordered adaptation of the Newman--Ziff method \cite{Newman2000}. The finite-size critical radius $r_c(N)$ is defined by the median of the directional wrapping distribution averaged over the two periodic axes. We examine finite-size scaling of the transition widths and estimate thermodynamic-limit thresholds where the extrapolation is sufficiently well supported. We also compute the critical volume fraction $\phi_c(N)$ from the union of the decorated disks at $r_c(N)$, using a geometric boundary-integration method related to that of Rintoul and Torquato \cite{Rintoul1995}.

In contrast to standard SHU systems (i.e., without the soft core), for which the critical percolation radius $r_c$ exhibits nearly monotonic behavior \cite{Zhang2016_transport}, the ultradense packings exhibit a nonmonotonic dependence of the estimated critical radius on $\chi$. The critical volume fraction $\phi_c$ likewise varies nonmonotonically, remaining near $0.80$ at higher $\chi$ despite decreasing core packing fractions, whereas the corresponding quantity for standard SHU systems increases over the range studied. To distinguish direct numerical measurements from thermodynamic-limit estimates, we report the $N=4000$ critical radii and volume fractions alongside the available finite-size extrapolations.

The rest of the paper is organized as follows. Section~\ref{sec:background} establishes the background on hyperuniformity (Sec.~\ref{subsec:hyperuniformity}), collective-coordinate optimization procedure with soft-core repulsion (Sec.~\ref{subsec:optimization}), nearest-neighbor functions and bounds (Secs.~\ref{subsec:nn}--\ref{subsec:nn_bounds}), and continuum percolation methodology, including finite-size scaling (Sec.~\ref{sec:percolation_methods}). Section~\ref{sec:results} reports void nearest-neighbor statistics and their geometric interpretation (Sec.~\ref{sec:void_statistics}), develops a piecewise analytical approximation for $H_V(r)$ (Sec.~\ref{sec:hv_approx}), and examines critical percolation radii, volume fractions, and global connectivity (Sec.~\ref{sec:percolation}). Finally, Sec.~\ref{sec:conclusions} summarizes the principal findings.

\section{\label{sec:background}Background and Methods}

\subsection{\label{subsec:hyperuniformity}Hyperuniformity}

Consider a many-particle system in $d$-dimensional Euclidean space $\mathbb{R}^d$ and a hyperspherical observation window $\Omega$ of radius $R$. The particle-number variance is defined by
\begin{equation}
\sigma_N^2(R)
\equiv
\langle N(R)^2\rangle
-
\langle N(R)\rangle^2,
\label{eq:2}
\end{equation}
where $N(R)$ denotes the number of particles within $\Omega$. A system is hyperuniform if the number variance grows more slowly than the observation-window volume in the large-$R$ limit, namely,
\begin{equation}
\lim_{R\rightarrow\infty}
\frac{\sigma_N^2(R)}{R^d}=0.
\label{eq:5}
\end{equation}
The connection between this real-space criterion and the structure factor $S(\mathbf{k})$ in reciprocal space is established through the number-variance relation \cite{Torquato2003,Torquato2018},
\begin{equation}
\sigma_N^2(R)
=
\langle N(R)\rangle
\left[
\frac{1}{(2\pi)^d}
\int_{\mathbb{R}^d}
S(\mathbf{k})\tilde{\alpha}(k;R)
\,d\mathbf{k}
\right],
\label{eq:3}
\end{equation}
where
\begin{equation}
\tilde{\alpha}(k;R)
=
\frac{
2^d\pi^{d/2}\Gamma(1+d/2)
[J_{d/2}(kR)]^2
}{k^d}
\label{eq:4}
\end{equation}
denotes the Fourier transform of the scaled intersection volume $\alpha(r;R)$ of two spherical windows of radius $R$. This relation directly connects the large-scale fluctuations of particle number to the long-wavelength behavior of the structure factor.

Equivalently, in reciprocal space, hyperuniformity requires the suppression of density fluctuations at long wavelengths, i.e., $\lim_{|\mathbf{k}|\rightarrow0}S(\mathbf{k})=0$. The asymptotic behavior of $S(\mathbf{k})$ near the origin therefore determines the scaling of the number variance. In particular, for a hyperuniform system characterized by $S(\mathbf{k})\sim|\mathbf{k}|^\alpha$ as $|\mathbf{k}|\rightarrow0$, the exponent $\alpha$ determines the large-$R$ scaling of $\sigma_N^2(R)$ and, consequently, the hyperuniformity class~\cite{Torquato2018,Zachary2009}:
\begin{equation}
\sigma_N^2(R) \propto
\begin{cases}
R^{d-1}, & \alpha > 1 \quad \text{(Class I)}, \\
R^{d-1} \ln R, & \alpha = 1 \quad \text{(Class II)}, \\
R^{d-\alpha}, & 0 < \alpha < 1 \quad \text{(Class III)},
\end{cases}
R \to \infty.
\label{eq:6}
\end{equation}

Stealthy hyperuniform systems form a subclass of Class I in which the structure factor vanishes over a finite range of wave numbers around the origin. Specifically,
\begin{equation}
S(\mathbf{k}) = 0 \quad \text{for} \quad 0 < |\mathbf{k}| \leq K,
\label{eq:7}
\end{equation}
where $K$ is the stealthiness cutoff. Thus, unlike generic hyperuniform systems, for which $S(\mathbf{k})$ vanishes only in the limit $|\mathbf{k}|\rightarrow 0$, SHU systems suppress density fluctuations over an entire finite region of reciprocal space. Notably, perfect crystals also satisfy the stealthy condition, since their structure factor vanishes for all wave numbers below the first Bragg peak, $|\mathbf{k}|<|\mathbf{k}_{\mathrm{Bragg}}|$.

The suppression of long-wavelength density fluctuations in disordered SHU systems leads to an additional geometric property known as the bounded-hole property, which was briefly discussed in the introduction. It has been conjectured \cite{Zhang2017_holes} and subsequently rigorously established \cite{Ghosh2018} that disordered SHU configurations cannot support arbitrarily large holes in the thermodynamic limit. Here, a hole refers to a spherical region in $\mathbb{R}^d$ containing no particle centers. This behavior is qualitatively distinct from that of typical disordered systems such as the Poisson point process, for which holes of arbitrarily large size can occur with nonzero probability in the thermodynamic limit.

The extent of stealthiness is controlled by the cutoff wavenumber $K$, which determines the size of the \textit{exclusion region} in reciprocal space and, equivalently, the number $M(K)$ of independently constrained wave vectors. It is therefore useful to define the stealthiness parameter $\chi$ as
\begin{equation}
\chi = \frac{M(K)}{d(N-1)},
\label{eq:8}
\end{equation}
which measures the fraction of configurational degrees of freedom constrained by the stealthy conditions relative to the total number of degrees of freedom $d(N-1)$ after removing the translational degrees of freedom \cite{Torquato2015_ensemble}. In the thermodynamic limit, $\chi$ can be expressed as
\begin{equation}
\chi = \frac{v_1(K)}{2\rho d (2\pi)^d},
\label{eq:9}
\end{equation}
where $v_1(R) = \pi^{d/2}R^d/\Gamma(1 + d/2)$ is the volume of a $d$-dimensional hypersphere of radius $R$, and $\rho$ is the number density.

The parameter $\chi$ also characterizes the dimensionality and degree of degeneracy of the ground-state manifold associated with the stealthy constraints \cite{Torquato2015_ensemble, Dawley2025}. As discussed in the following section, SHU configurations can be realized as ground states of an appropriately chosen potential energy. For small $\chi$, only a small fraction of the configurational degrees of freedom are constrained, resulting in a highly degenerate ground-state manifold that contains a large number of disordered configurations. As $\chi$ increases, the configurational dimensionality per particle $d_C$ of this manifold decreases according to $d_C = d(1-2\chi)$ for $0\leqslant\chi\leqslant\frac{1}{2}$ in the thermodynamic limit, and vanishes at $\chi=1/2$. In two and three dimensions, configurations obtained under the standard sampling and optimization protocols are typically disordered for \(\chi < 1/2\), whereas crystalline configurations become predominant beyond the corresponding transition regime \cite{Torquato2015_ensemble}. Importantly, periodic configurations are also contained within the broader ground-state manifold and constitute a zero-measure subset; consequently, their occurrence depends on the sampling measure and they are not typically obtained through the collective-coordinate optimization procedure described in the following section.

%%%%%%%%%%%%%%%%%%%%%%%%%%%%%%%%%%%%%%%%%%%%

\subsection{\label{subsec:optimization} Collective-coordinate optimization procedure with soft-core repulsion}

We obtain the disordered SHU configurations considered in this work through a modified collective-coordinate optimization scheme \cite{Torquato2015_ensemble}, following the procedure introduced in \cite{Kim2025}. The corresponding potential energy is defined as
\begin{equation}
\Phi(\mathbf{r}^N)
=
\frac{\rho}{2}
\sum_{\mathbf{k}\neq 0}
\tilde{v}(\mathbf{k})\mathcal{S}(\mathbf{k})
+
\sum_{i<j}u(r_{ij}),
\label{eq:10}
\end{equation}
with
\begin{equation}
\frac{\tilde{v}(\mathbf{k})}{v_0}
=
\Theta(K-|\mathbf{k}|),
\qquad
\frac{u(r)}{\epsilon_0}
=
\left(1-\frac{r}{\sigma}\right)^2
\Theta(\sigma-r).
\label{eq:11}
\end{equation}

Here, $\mathcal{S}(\mathbf{k})$ is the static structure factor of a single configuration, $u(r_{ij})$ is a soft-core pair potential that penalizes interparticle separations smaller than $\sigma$, and $\Theta(x)$ denotes the Heaviside step function. The parameters $v_0$ and $\epsilon_0$ set the respective energy scales and can be chosen to improve the numerical efficiency of the optimization procedure.

The non-negativity of $\mathcal{S}(\mathbf{k})$ and of both terms in Eq.~(\ref{eq:10}) guarantees that $\Phi(\mathbf{r}^N) \geq 0$. Hence, achieving a zero-energy ground state requires each contribution to $\Phi(\mathbf{r}^N)$ to vanish separately. The resulting configurations therefore satisfy the stealthy hyperuniform condition in Eq.~(\ref{eq:7}), while the soft-core repulsion enforces $r_{ij}\geq\sigma$ for all $i\neq j$. The zero-energy ground states consequently satisfy both the stealthy hyperuniform constraint and the minimum-separation constraint. The specific forms of $\tilde{v}(\mathbf{k})$ and $u(r)$ do not affect the set of possible zero-energy ground states, provided these constraints are satisfied \cite{Kim2025}.

For a given number density $\rho$, decorating each point with a disk of radius $a=\sigma/2$ gives the packing fraction $\phi=\rho v_1(\sigma/2)$. The extent to which this packing fraction can be increased while satisfying the stealthy conditions depends critically on the inclusion of soft-core repulsion. In its absence, the average maximum packing fraction vanishes in the thermodynamic limit, whereas the soft-core constraint permits substantially larger packing fractions with weak system-size dependence \cite{Kim2025}.

For fixed $\chi$ and $d$, increasing the target separation $\sigma$ imposes progressively stronger restrictions on the accessible zero-energy configurations. Following \cite{Kim2025}, we denote by $\sigma_{\max}$ the largest target separation attained under the adopted numerical optimization and ground-state success criterion. The corresponding packing fraction is
\begin{equation}
\phi_{\max}(\chi,d)
=
\rho v_1(\sigma_{\max}/2),
\label{eq:12}
\end{equation}
which characterizes the largest packing fraction obtained by that protocol, rather than a rigorously established global optimum. The loss of accessible zero-energy states upon increasing $\sigma$ is consistent with a satisfiable--unsatisfiable (SAT--UNSAT) transition \cite{Mezard2009,Franz2017,Torquato2025_glasses}. The values of $\phi_{\max}(\chi,d=2)$ adopted from \cite{Kim2025} are listed in Table~\ref{table:phi_max}.

To generate the disordered ground-state configurations, we numerically minimize $\Phi(\mathbf{r}^N)$ at fixed $d$, $\chi$, $N$, and $\sigma$, starting from independently generated random initial configurations \cite{Kim2025}. We employ the low-storage Broyden--Fletcher--Goldfarb--Shanno (L-BFGS) algorithm \cite{Liu1989,Nocedal1980} and terminate the minimization when $\Phi < 7\chi\times10^{-20}$ or when the number of function evaluations exceeds $5\times10^6$ \cite{Kim2025}. In the present work, the initial configurations are generated at unit number density, $\rho=1$, in a square simulation cell of side length $L$ with PBC, where $L$ is determined by the number of particles, $N$. The resulting zero-energy configurations constitute the disordered ultradense SHU ground-state ensemble used in the subsequent analysis of the void nearest-neighbor statistics and continuum percolation properties.

%%%%%%%%%%%%%%%%%%%%%%%%%%%%%%%%%%%%%%%%%%%%

\subsection{\label{subsec:nn}Nearest-neighbor functions}

Nearest-neighbor functions characterize the probability distribution of distances from a reference location to the nearest particle in a many-body system. For the ultradense SHU packings studied here, the particle nearest-neighbor function \cite{Torquato1990_nn,Torquato2002} has been previously examined by Kim and Torquato \cite{Kim2025}; we instead focus on the corresponding void quantity, the void nearest-neighbor probability density function \(H_V(R)\). Unlike the particle nearest-neighbor function, in which the reference sphere is centered at an actual point of the point process, \(H_V(R)\) considers a sphere centered at an arbitrary point in space and measures the distance to the nearest particle. It is defined as \cite{Torquato2002}:
\begin{equation}
    \begin{aligned}
    H_{V}(R)dR = {} & \parbox[t]{0.72\columnwidth}{Probability that the nearest point of the point process lies at a distance between \(R\) and \(R+dR\) from a randomly chosen point in \(\mathbb{R}^d\).}
    \end{aligned}
    \label{eq:13}
\end{equation}

The void exclusion probability $E_{V}(R)$ is the complementary cumulative distribution function associated with $H_{V}(R)$:
\begin{equation}
E_{V}(R) = \int_{R}^{\infty} H_{V}(x) dx,
\label{eq:14}
\end{equation}

so that \(E_V(R)\) decreases monotonically with increasing \(R\) \cite{Torquato2002}. Equivalently, \(E_V(R)\) has the following probabilistic interpretation:
\begin{equation}
    \begin{aligned}
    E_{V}(R) = {} & \parbox[t]{0.72\columnwidth}{Probability of finding a randomly placed spherical cavity of radius $R$ empty of any points.}
    \end{aligned}
\label{eq:15}
\end{equation}

A useful geometric interpretation is obtained by placing a sphere of radius \(R\) around each particle in a given realization. The fraction of space that lies outside the union of these spheres is then given by the void exclusion probability \(E_V(R)\). Differentiating Eq.~(\ref{eq:14}) with respect to \(R\) and multiplying by negative one yields the corresponding probability density
\begin{equation}
H_{V}(R) = -\frac{\partial E_{V}}{\partial R}.
\label{eq:16}
\end{equation}

For $d \ge 2$, the behavior of the void statistics at $R$ = 0 follows directly from their probabilistic definitions
\begin{equation}
E_{V}(0) = 1, \qquad H_{V}(0) = 0.
\label{eq:17}
\end{equation}

More generally, the void functions admit an infinite-series representation in terms of integrals over the \(n\)-particle density correlation functions \cite{Torquato2002,Torquato1990_nn}. For a translationally invariant point process, the void exclusion probability takes the form
\begin{align}
E_{V}(R) = {} & 1 + \sum_{k=1}^{\infty} \frac{(-1)^{k}\rho^{k}}{k!} \int_{\mathbb{R}^{d}} g_{k}(\mathbf{r}_{1},\dots,\mathbf{r}_{k}) \nonumber \\
& \times \prod_{j=1}^{k} \Theta(R - |\mathbf{x} - \mathbf{r}_{j}|) d\mathbf{r}_{j},
\label{eq:18}
\end{align}
where \(g_n\) denotes the \(n\)-particle correlation function and \(\Theta(x)\) is the Heaviside step function. Applying Eq.~(\ref{eq:16}) to this expansion gives the corresponding series representation for \(H_V(R)\).

The series in Eq.~(\ref{eq:18}) can equivalently be recast in terms of intersection volumes of spheres
\begin{align}
E_V(R) = {}& 1+
\sum_{k=1}^{\infty}
\frac{(-1)^k\rho^k}{k!}
\int_{(\mathbb{R}^d)^{k-1}}
g_k(\mathbf{0},\mathbf{r}_2,\ldots,\mathbf{r}_k)
\nonumber\\
&\times
v_k^{\mathrm{int}}
(\mathbf{0},\mathbf{r}_2,\ldots,\mathbf{r}_k;R)
\prod_{j=2}^{k}d\mathbf{r}_j.
\label{eq:19}
\end{align}
where
\begin{equation}
v_{n}^{\text{int}}(\mathbf{r}_{1},\dots,\mathbf{r}_{n};R) = \int d\mathbf{x} \prod_{j=1}^{n} \Theta(R - |\mathbf{x} - \mathbf{r}_{j}|)
\label{eq:20}
\end{equation}
is the intersection volume of $n$ equal spheres of radius $R$ centered at positions $\mathbf{r}_{1},\dots,\mathbf{r}_{n}$. Specifically, for two $d$-dimensional spheres separated by a distance \(r\), we have \(v_{2}^{\text{int}}(r;R) = v_{1}(R)\alpha(r;R)\), where \(v_{1}(R)=\pi^{d/2}R^d/\Gamma(1+d/2)\) is the \(d\)-dimensional volume of a sphere of radius \(R\), and \(\alpha(r;R)\) is the corresponding dimensionless overlap fraction. For a single realization of \(N\) points within a large volume \(V\) in \(\mathbb{R}^{d}\), we have
\begin{align}
E_{V}(R) = {} & 1 - \rho v_{1}(R) + \frac{1}{V} \sum_{i<j} v_{2}^{\text{int}}(r_{ij};R) \nonumber \\
& - \frac{1}{V} \sum_{i<j<k} v_{3}^{\text{int}}(\mathbf{r}_{ij},\mathbf{r}_{ik},\mathbf{r}_{jk};R) + \cdots, 
\label{eq:21}
\end{align}
where \(N\) is assumed to be sufficiently large that boundary effects can be neglected. The term \(\rho v_{1}(R)=\sum_{i=1}^{N}v_{1}(R)/V\) is a one-body contribution that depends only on the number density and is therefore independent of the particular particle configuration. The remaining terms involve intersection volumes associated with increasingly large groups of particles, with \(v_{2}^{\mathrm{int}}\), \(v_{3}^{\mathrm{int}}\), and higher-order \(v_{n}^{\mathrm{int}}\) describing pair, triplet, and \(n\)-body contributions, respectively. Thus, apart from the constant first term, \(E_V(R)\) can be viewed as a many-body potential of the general form discussed in \cite{Torquato2010_quantizer}.

%%%%%%%%%%%%%%%%%%%%%%%%%%%%%%%%%%%%%%%%%%%%

\subsection{\label{subsec:nn_bounds}Rigorous bounds on the nearest-neighbor functions}

Rigorous upper and lower bounds are available for the canonical \(n\)-point correlation function \(H_{n}(\mathbf{x}^{m};\mathbf{x}^{p-m};\mathbf{r}^{q})\), where \(n=p+q\) and \(m\le p\), for point processes in \(\mathbb{R}^{d}\) \cite{Torquato2002,Torquato1990_nn,Torquato2008}. The void exclusion probability and the nearest-neighbor probability density function arise as special cases of the canonical \(n\)-point correlation function, and therefore inherit corresponding bounds. Let \(X\) denote either \(E_V\) or \(H_V\), and let \(X^{(k)}\) denote the \(k\)th term in the series expansion of the respective function. Define the partial sum
\begin{equation}
W^{l} = \sum_{k=0}^{l} (-1)^{k} X^{(k)},
\label{eq:22}
\end{equation}
the established inclusion--exclusion bounds yield
\begin{align}
X \le W^{l} & \quad \text{for } l \text{ even}, \nonumber \\
X \ge W^{l} & \quad \text{for } l \text{ odd}.
\label{eq:23}
\end{align}

For the void exclusion probability $E_V(R)$, the first three successive bounds are
\begin{equation}
E_V(R) \le 1,
\label{eq:24}
\end{equation}
\begin{equation}
E_V(R) \ge 1-\rho v_1(R),
\label{eq:25}
\end{equation}
and
\begin{align}
E_V(R) \le {}&
1-\rho v_1(R) \nonumber\\
&+\frac{\rho^2}{2}s_1(1)
\int_0^{2R}x^{d-1}
v_2^{\mathrm{int}}(x;R)g_2(x)\,dx,
\label{eq:26}
\end{align}
where $v_2^{\mathrm{int}}(x;R)$ denotes the intersection volume of two $d$-dimensional spheres of radius $R$ whose centers are separated by $x$. Applying the corresponding bounds directly to the void nearest-neighbor probability density $H_V(R)$ gives
\begin{equation}
H_V(R) \le \rho s_1(R),
\label{eq:27}
\end{equation}
and
\begin{align}
H_V(R) \ge {}&
\rho s_1(R) \nonumber\\
&-\frac{\rho^2}{2}s_1(1)
\int_0^{2R}x^{d-1}
s_2^{\mathrm{int}}(x;R)g_2(x)\,dx,
\label{eq:28}
\end{align}
where
$s_2^{\mathrm{int}}(x;R)
\equiv \partial v_2^{\mathrm{int}}(x;R)
/\partial R$
is the derivative of the intersection volume with respect to the sphere radius.

%%%%%%%%%%%%%%%%%%%%%%%%%%%%%%%%%%%%%%%%%%%%%%%%
\subsection{\label{sec:percolation_methods} Percolation, cumulative wrapping probabilities, and finite-size scaling}

We characterize the global connectivity of the 2D ultradense SHU disk packings through continuum percolation. Each point in a configuration of $N$ particles at unit number density $\rho=N/L^2=1$ is decorated by a disk of variable radius $r$ in a square simulation cell of side length $L$ with PBC. Unlike the fully penetrable decorations of standard SHU point configurations considered in \cite{Zhang2016_transport}, the present configurations already contain nonoverlapping disks of core radius $a_{\mathrm{core}}=\sigma/2$. Increasing $r$ beyond $a_{\mathrm{core}}$ therefore produces penetrable concentric shells around the impenetrable cores, as in the penetrable-concentric-shell (PCS) model \cite{Lee1988,Lee1990,Torquato2002}. Two particles are connected whenever their decorated disks overlap or touch, i.e.,
\begin{equation}
    d_{ij}\equiv\left\|\mathbf r_i-\mathbf r_j\right\|_{\mathrm{PBC}}\leq 2r,
    \label{eq:perc_connectivity}
\end{equation}
where $d_{ij}$ is the minimum-image distance between particle centers. A cluster is a connected component of this geometric graph. Under PBC, percolation is identified through the formation of noncontractible clusters that wrap around the simulation cell. We record wrapping events independently along the two periodic directions and use their cumulative probabilities to estimate the percolation threshold, as described below. The critical outer radius determines the shell thickness $r_c-a_{\mathrm{core}}$ and impenetrability parameter $\lambda=a_{\mathrm{core}}/r_c$. The corresponding volume fraction $\phi_c$ is defined by the area of the union of the decorated disks divided by $L^2$, equivalently $\phi_c=1-E_V(r_c)$ for the ensemble evaluated at the specified radius. Because the shells can overlap, this fraction is generally not equal to $\rho\pi r_c^2$. Contacts between impenetrable cores are counted as connections, so the criterion characterizes topological connectivity rather than finite conductance across potentially point-like contacts.

To identify wrapping events efficiently, we employ a distance-ordered, event-driven adaptation of Newman--Ziff cluster tracking \cite{Newman2000,Newman2001}, using displacement-augmented union--find operations to detect periodic winding \cite{Mertens2012}. For fixed particle centers, the connectivity graph changes only when growing disks first overlap at a pair-contact radius $r_{ij}=d_{ij}/2$. Processing these events in ascending order therefore identifies the first-wrapping radii without radius-step discretization error. Candidate pairs are identified using a periodic axis-aligned bounding-box search with cutoff $d_{\mathrm{cut}}=\min(3,L/2)$. Each unordered pair is retained once, and the resulting $M$ bonds are sorted by distance. The cutoff is sufficient provided that wrapping occurs before $r=d_{\mathrm{cut}}/2$, which can be checked numerically. Sorting requires $O(M\log M)$ time, while subsequent union--find operations have nearly constant amortized cost \cite{Tarjan1975}.

To detect periodic wrapping, the union--find structure tracks the unwrapped displacement $\mathbf t_i=\mathbf R_{\mathrm{root}(i)}-\mathbf R_i$ from each particle to its cluster root. When a bond joins two particles already belonging to the same cluster, it closes a cycle with winding vector
\begin{equation}
    \mathbf W_{ij}
    =\frac{\boldsymbol\delta_{ij}-(\mathbf t_i-\mathbf t_j)}{L},
    \label{eq:perc_winding}
\end{equation}
where $\boldsymbol\delta_{ij}$ is the minimum-image displacement from particle $i$ to particle $j$. A nonzero component of $\mathbf W_{ij}\in\mathbb Z^2$ indicates wrapping along the corresponding periodic direction. For each independent realization $k$, we record the first radii $r_{x,k}$ and $r_{y,k}$ at which wrapping occurs along the two directions.

The threshold estimator is based on the cumulative probability of directional wrapping. For $n_N$ independent configurations of size $N$, we define
\begin{align}
    R_{N,x}(r)&=\frac{1}{n_N}\sum_{k=1}^{n_N}\Theta(r-r_{x,k}),\nonumber\\
    R_{N,y}(r)&=\frac{1}{n_N}\sum_{k=1}^{n_N}\Theta(r-r_{y,k}),\nonumber\\
    R_N(r)&=\frac{R_{N,x}(r)+R_{N,y}(r)}{2}.
    \label{eq:perc_cumulative}
\end{align}
Here, $R_N(r)$ is the probability of wrapping in a selected direction, averaged over the two periodic directions, rather than the probability of wrapping in either direction. Although the two directional thresholds from a given realization are correlated, their average incorporates information from both directions without treating them as independent configurations. Unlike the probability $P_1(r)$ of wrapping in exactly one direction \cite{Newman2000}, $R_N(r)$ increases monotonically with $r$. In the earlier study of standard SHU systems \cite{Zhang2016_transport}, the percolation threshold was estimated by locating the maximum of $P_1(r)$ through quadratic fitting. However, the resulting thresholds showed no clear systematic finite-size dependence, leading the authors to use their largest-system results as estimates of the thermodynamic thresholds. Here, we instead employ the monotonic cumulative wrapping probability $R_N(r)$, which avoids peak fitting and provides a more direct threshold estimator for the limited ensembles considered.

For a given probability level $\Pi$, we define $r_N(\Pi)$ as the smallest radius at which $R_N(r)$ reaches $\Pi$. These quantiles are obtained directly from the recorded first-wrapping radii. We define the finite-size critical radius and transition width as
\begin{align}
    r_c(N)&\equiv r_N(0.50),\nonumber\\
    \Delta r(N)&\equiv r_N(0.85)-r_N(0.15).
    \label{eq:perc_quantiles}
\end{align}
Here, $r_c(N)$ is the median wrapping radius, while $\Delta r(N)$ characterizes the width of the percolation transition. 

We examine finite-size scaling by varying $N$ at fixed stealthiness $\chi$, with unit number density $\rho=1$ and packing fraction $\phi=\phi_{\max}(\chi)$. Near a continuous percolation transition, the connectedness correlation length is expected to diverge as $\xi\sim|r-r_c(\infty)|^{-\nu}$, where $\nu$ is the correlation-length critical exponent. With $L=\sqrt{N/\rho}$, the finite-size scaling hypothesis for the wrapping probability gives \cite{Hovi1995,Skvor2007}
\begin{equation}
    R_N(r)\simeq\mathcal F\!\left([r-r_c(\infty)]L^{1/\nu}\right),
    \label{eq:perc_fss}
\end{equation}
up to finite-size corrections and a nonuniversal scale factor. Consequently, the transition width and finite-size critical radius are expected to scale asymptotically as
\begin{align}
    \Delta r(N)&\simeq A N^{-1/(2\nu)},\nonumber\\
    r_c(N)-r_c(\infty)&\simeq B N^{-1/(2\nu)}.
    \label{eq:perc_width_shift}
\end{align}
For conventional two-dimensional percolation, $\nu=4/3$, giving $\Delta r(N)\propto N^{-3/8}$, consistent with previous continuum percolation studies \cite{Lee1990,Mertens2012}. We test this scaling behavior rather than assume its validity for the correlated ultradense SHU ensembles. From the slope $m$ of $\ln\Delta r(N)$ versus $\ln N$, we extract an effective exponent $\nu_{\mathrm{eff}}=-1/(2m)$.

When the finite-size data support the scaling relations in Eq.~(\ref{eq:perc_width_shift}), eliminating their common size dependence gives
\begin{equation}
    r_c(N)\simeq r_c(\infty)+C\,\Delta r(N),
    \label{eq:perc_extrapolate}
\end{equation}
allowing $r_c(\infty)$ to be estimated from the intercept of a linear fit. We additionally test the scaling behavior by plotting $R_N(r)$ against $[r-r_c(\infty)]N^{1/(2\nu)}$, which reduces to $[r-r_c(\infty)]N^{3/8}$ for conventional two-dimensional percolation \cite{Hovi1995,Skvor2007}. Because finite-size corrections and contact-pinned transitions can affect these scaling relations, we report thermodynamic extrapolations only when the fits are sufficiently stable. Otherwise, the fitted exponents are interpreted as effective finite-size quantities rather than evidence for a distinct universality class.

%%%%%%%%%%%%%%%%%%%%%%%%%%%%%%%%%%%%%%%%%%%%%%%%%%%%%%

We determine the finite-size critical percolation volume fraction $\phi_c(N)$ from the union of the decorated disks at the median wrapping radius $r_c(N)$. Following the geometric boundary-based approach of Rintoul and Torquato \cite{Rintoul1995}, we compute the union area $A_{\mathrm{union}}(r)$ directly using Green's theorem. Rather than explicitly tracing individual void boundaries, we integrate over the exposed circular arcs of the disk union and the covered segments of the simulation-cell boundary, accounting for disk overlaps and periodic images. For each realization, the uncovered volume fraction is $1-A_{\mathrm{union}}(r)/L^2$, which equals the corresponding void exclusion probability. Averaging over $n_N$ independent realizations gives
\begin{equation}
\phi_c(N)
=
\frac{1}{n_N L^2}
\sum_{k=1}^{n_N}
A_{\mathrm{union}}^{(k)}[r_c(N)]
=
1-E_{V,N}[r_c(N)],
\label{eq:perc_phi_c}
\end{equation}
where $E_{V,N}(r)$ is the ensemble-averaged void exclusion probability for systems of size $N$. All realizations are evaluated at the same $r_c(N)$ rather than at their individual first-wrapping radii.

To examine the thermodynamic limit, we fit the finite-size area fractions to
\begin{equation}
    \phi_c(N)\simeq\phi_c(\infty)+D N^{-3/8},
    \label{eq:perc_phi_fss}
\end{equation}
using the conventional two-dimensional percolation exponent $\nu=4/3$. The intercept provides an estimate of $\phi_c(\infty)$ when this scaling form is supported by the data. As in the critical-radius analysis, we interpret such extrapolations cautiously for contact-pinned transitions or ensembles without a clear scaling regime.

\section{\label{sec:results}Results}

\subsection{Void nearest-neighbor statistics}
\label{sec:void_statistics}

\begin{figure}[t]
    \centering
    \includegraphics[width=\columnwidth]{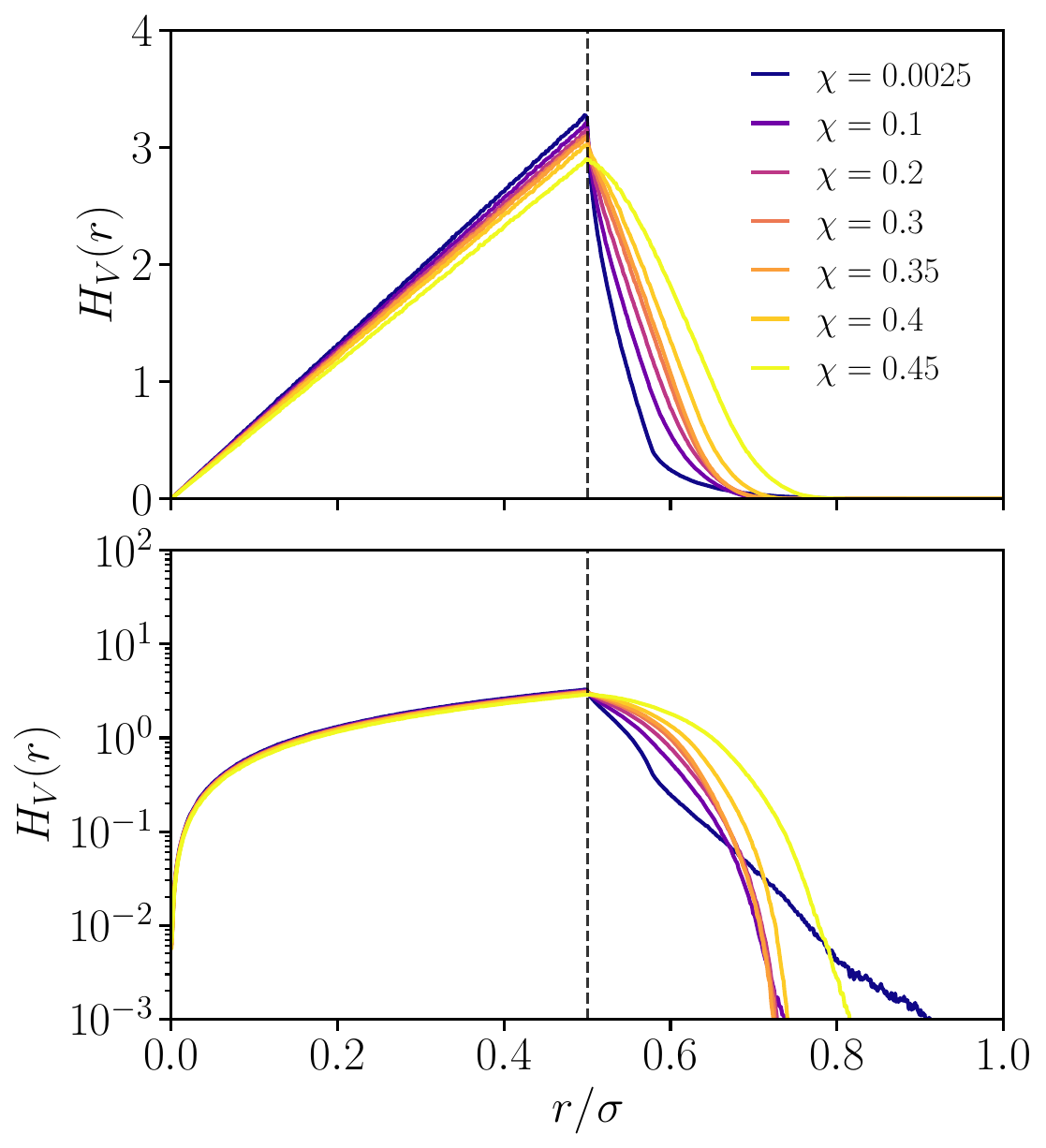}
    \caption{
    Void nearest-neighbor probability density function $H_V(r)$ for 2D ultradense SHU ground-state packings at $\phi_{\max}$ with $N=400$, for $\chi=0.0025$, $0.10$, $0.20$, $0.30$, $0.35$, $0.40$, and $0.45$. The dashed line at $r/\sigma=0.50$ indicates the soft-core disk radius $\sigma/2$. The upper and lower panels show the same data on linear and logarithmic scales, respectively, to highlight the behavior of $H_V(r)$ in the tail. No qualitative differences are observed upon varying the system size $N$ (see Supplemental Material \cite{SM}).
    }
    \label{fig:hv}
\end{figure}

We first examine the void nearest-neighbor probability density \(H_V(r)\) for two-dimensional ultradense SHU ground-state disk packings. Figure~\ref{fig:hv} shows \(H_V(r)\) for packings at their respective maximum packing fractions \(\phi_{\max}\), with \(N=400\) and \(0.0025 \leq \chi \leq 0.45\). The results are obtained from independently generated realizations in a square cell with PBC at unit number density, \(\rho=1\). For each realization, \(H_V(r)\) and \(E_V(r)\) are computed using \(10^4\) randomly selected reference points, beyond which no appreciable improvement in numerical accuracy is observed. Moreover, \(H_V(r)\) exhibits negligible dependence on system size over the range considered. The corresponding numerical convergence tests, the number of statistically independent configurations used at each state point, and additional computational details are provided in the Supplemental Material \cite{SM}. We therefore restrict the analysis below to the \(N=400\) systems. The packings are examined at their respective maximum packing fractions \(\phi_{\max}(\chi,d=2)\), which decrease monotonically with increasing \(\chi\) (Table~\ref{table:phi_max}).

\begin{table}[b]
\centering
\caption{$\phi_{\max}(\chi,d)$ for the 2D ultradense SHU ground-state packings, adopted from \cite{Kim2025}. For given $d$ and $\chi$, $\phi_{\max}(\chi,d)=\rho v_1(\sigma_{\max}/2)$ is defined as the largest target packing fraction that generates at least five ground states from 50 random initial conditions across the system sizes $N$ considered in \cite{Kim2025}.}
\label{table:phi_max}
\setlength{\tabcolsep}{10pt}
\begin{tabular}{c c}
\hline\hline
$\chi$ & $\phi_{\max}(\chi,d=2)$ \\
\hline
0.0025 & 0.86 \\
0.10   & 0.82 \\
0.20   & 0.79 \\
0.30   & 0.77 \\
0.35   & 0.76 \\
0.40   & 0.73 \\
0.45   & 0.67 \\
\hline\hline
\end{tabular}
\end{table}

A prominent feature of \(H_V(r)\) for the 2D ultradense SHU ground-state packings is a cusp at \(r=\sigma/2\) when \(\phi=\phi_{\max}\), which persists throughout the range of $\chi$ examined (Fig.~\ref{fig:hv}). The void-space statistics of SHU configurations without a soft-core repulsion were previously investigated in \cite{Zhang2016_transport}, including the pore-size functions and related geometrical properties of two-phase media obtained by decorating SHU point configurations with spheres. The cusp observed here is therefore a distinct feature of the ultradense SHU packings generated by incorporating the soft-core term into the potential [Eqs.~(\ref{eq:10}) and~(\ref{eq:11})].

The location \(r=\sigma/2\) follows directly from the minimum-separation constraint \(r_{ij}\geq\sigma\). For \(r<\sigma/2\), exclusion disks of radius \(r\) centered on distinct particles cannot overlap, so the configuration-dependent intersection terms in Eqs.~(\ref{eq:19})--(\ref{eq:21}) vanish and the void nearest-neighbor density takes the exact form \(H_V(r)=\rho s_1(r)\). At \(r=\sigma/2\), exclusion disks centered on contacting particle pairs first touch, and for \(r>\sigma/2\) their pair-intersection contribution becomes nonzero. Thus, the minimum-separation constraint fixes the earliest distance at which pair geometry can modify the exact small-\(r\) behavior.

\begin{figure}[t]
    \centering
    \includegraphics[width=\columnwidth]{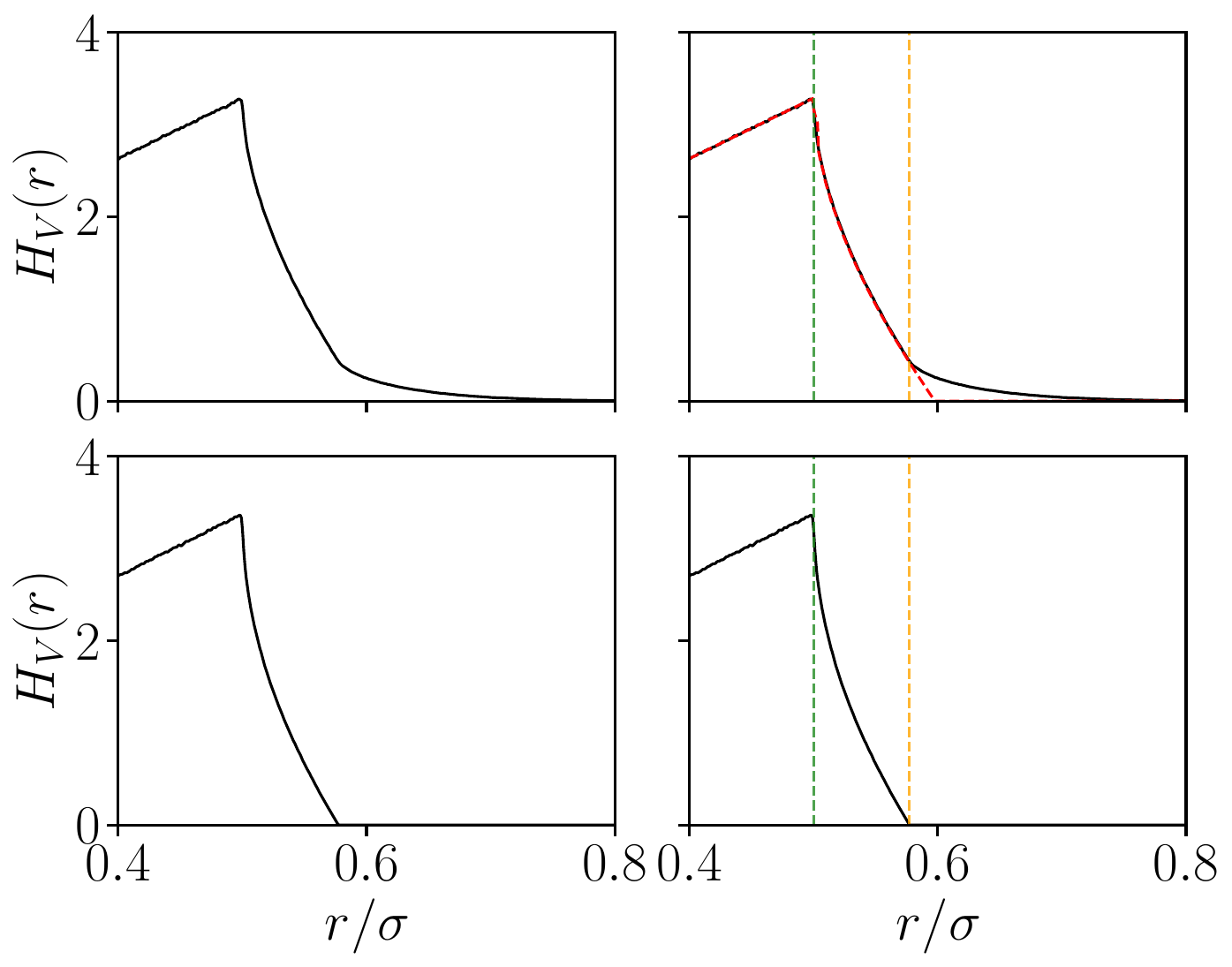}
    \caption{Geometric interpretation of the void nearest-neighbor probability density $H_V(r)$ for 2D ultradense SHU ground-state packings at $\chi=0.0025$ and $\phi=0.86=\phi_{\max}$ ($N=400$, top row) and the triangular lattice ($N=418$, bottom row). The triangular-lattice size $N=418$ is the closest to $N=400$ among those tabulated in \cite{Uche2004} that accommodate a nearly undeformed triangular lattice in a square periodic cell. The left panels show the numerical $H_V(r)$, while the right panels additionally mark the characteristic radii $r=\sigma/2$ (green) and $r=\sigma/\sqrt{3}$ (orange). The red dashed curve in the upper-right panel denotes the lower bound from Eq.~(\ref{eq:28}).}
    \label{fig:poly_cusps}
\end{figure}

The same characteristic scale has a natural counterpart in periodic crystalline packings. For the square lattice, the explicitly calculated \(H_V(r)\) exhibits a sharp feature at \(r=\sigma/2\), followed by compact support terminating at \(r=\sigma/\sqrt{2}\), corresponding to the largest void compatible with the square-lattice geometry \cite{Middlemas2020Nearest}. We observe the same feature at \(r=\sigma/2\) in our corresponding calculation for the triangular lattice, although its support terminates at \(r=\sigma/\sqrt{3}\), the maximum hole radius permitted by the triangular-lattice geometry (Fig.~\ref{fig:poly_cusps}). These lattice examples illustrate that the onset scale is fixed by contact, whereas the subsequent form and upper extent of \(H_V(r)\) depend on the surrounding geometry.

\begin{figure*}[p]
\centering

% chi = 0.35
\raisebox{0.30\textwidth}{\makebox[0pt][r]{\footnotesize (i)\hspace{0.4em}}}
\includegraphics[width=0.32\textwidth]{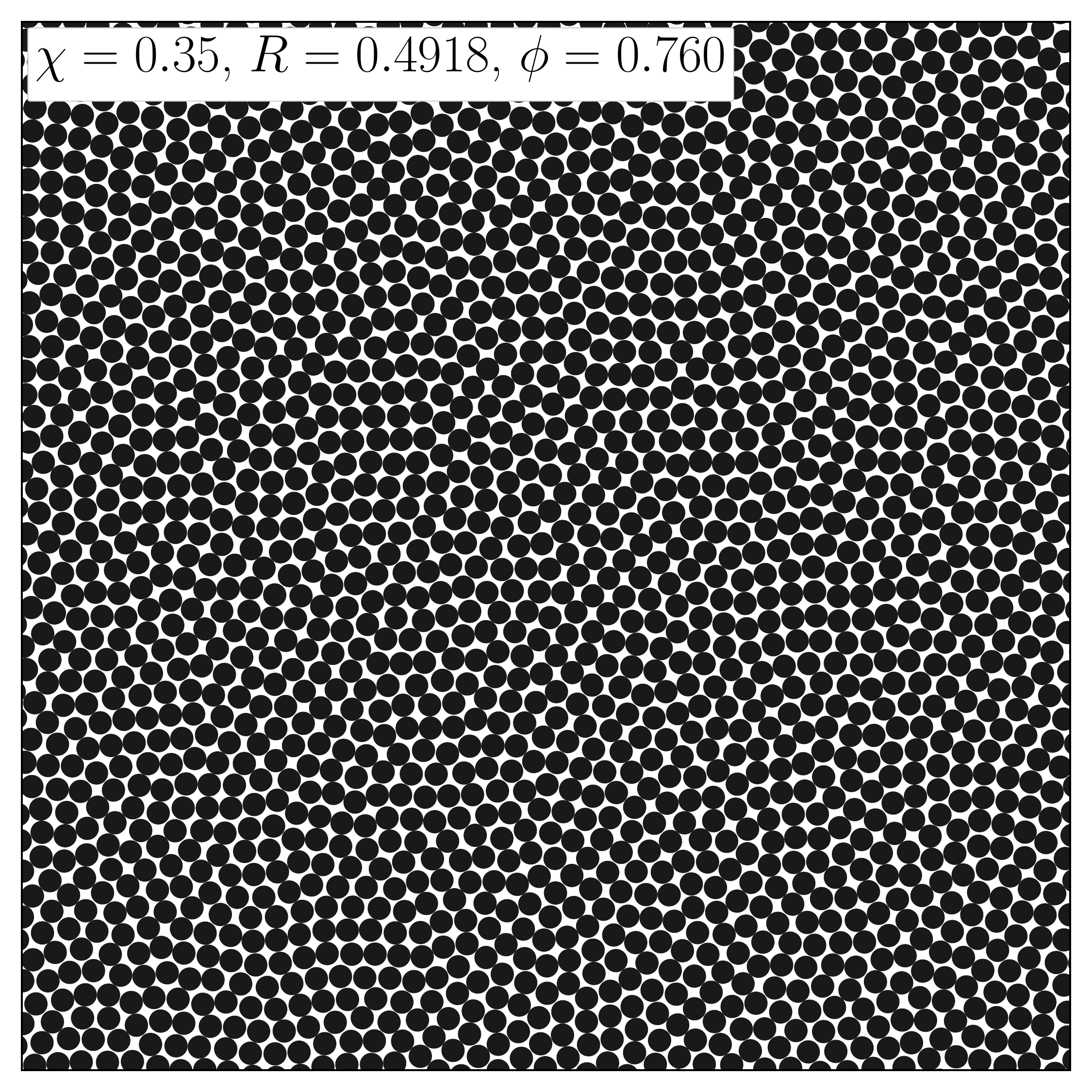}
\hspace{0.03\textwidth}
\raisebox{0.30\textwidth}{\makebox[0pt][r]{\footnotesize (j)\hspace{0.4em}}}
\includegraphics[width=0.32\textwidth]{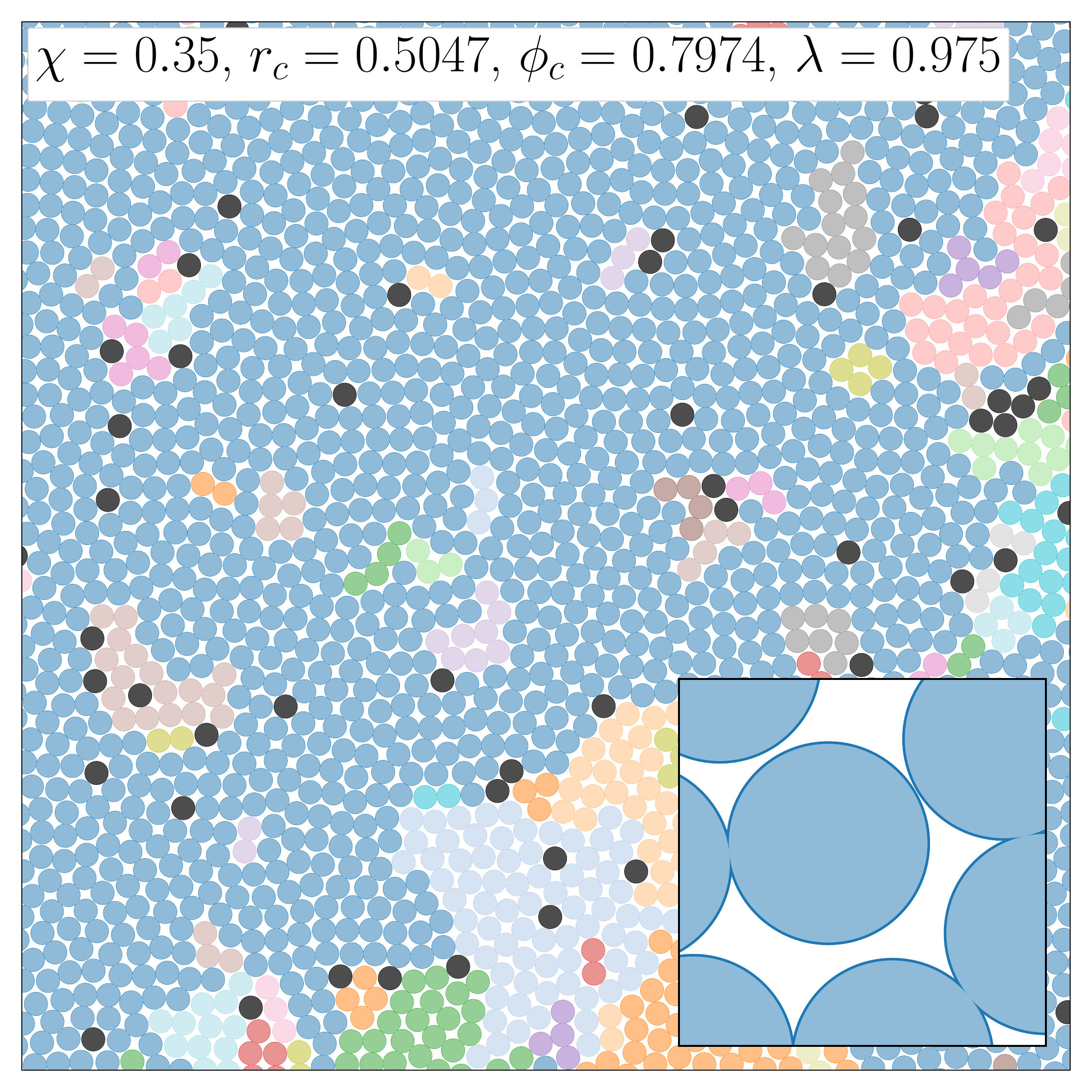}

\vspace{0.1em}

% chi = 0.40
\raisebox{0.30\textwidth}{\makebox[0pt][r]{\footnotesize (k)\hspace{0.4em}}}
\includegraphics[width=0.32\textwidth]{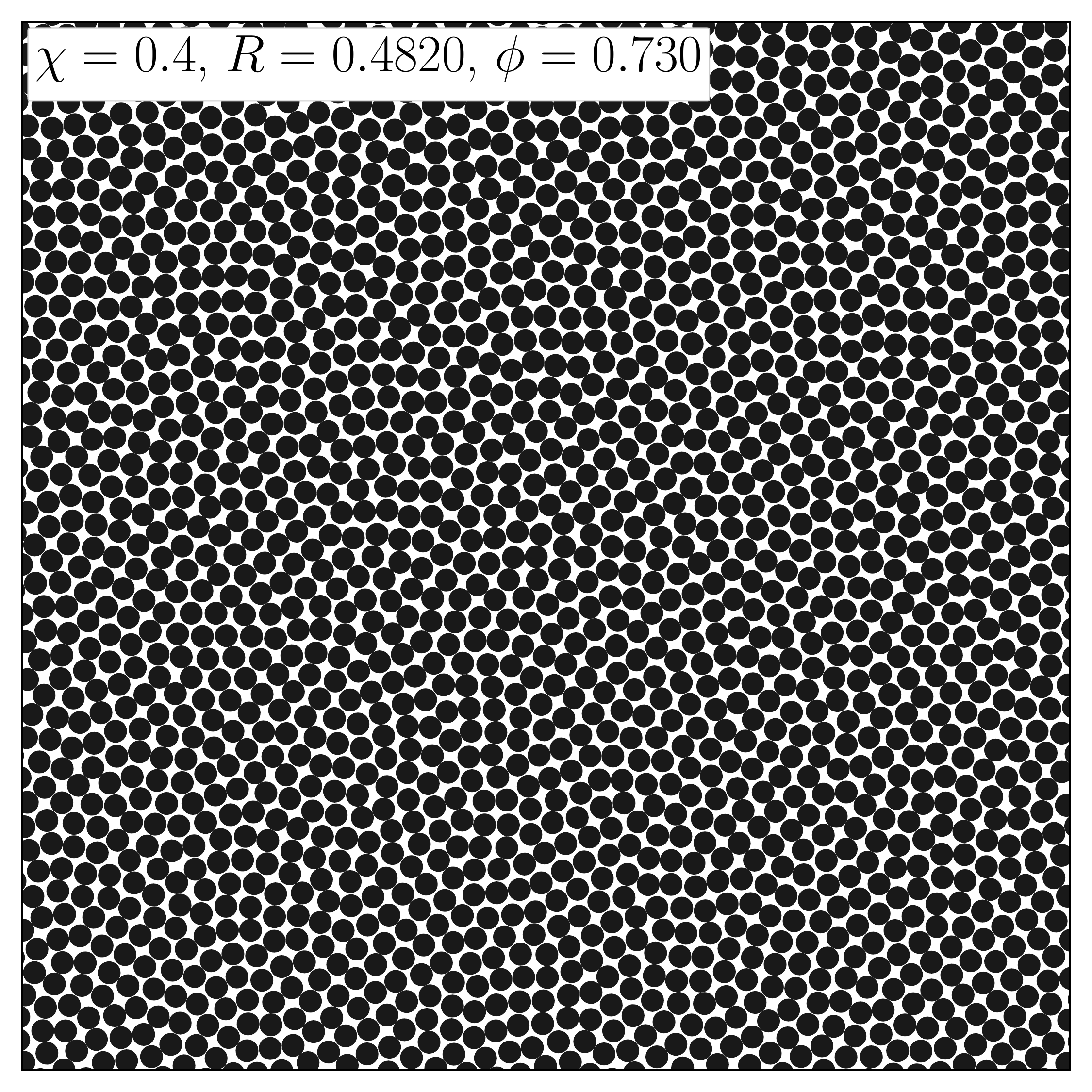}
\hspace{0.03\textwidth}
\raisebox{0.30\textwidth}{\makebox[0pt][r]{\footnotesize (l)\hspace{0.4em}}}
\includegraphics[width=0.32\textwidth]{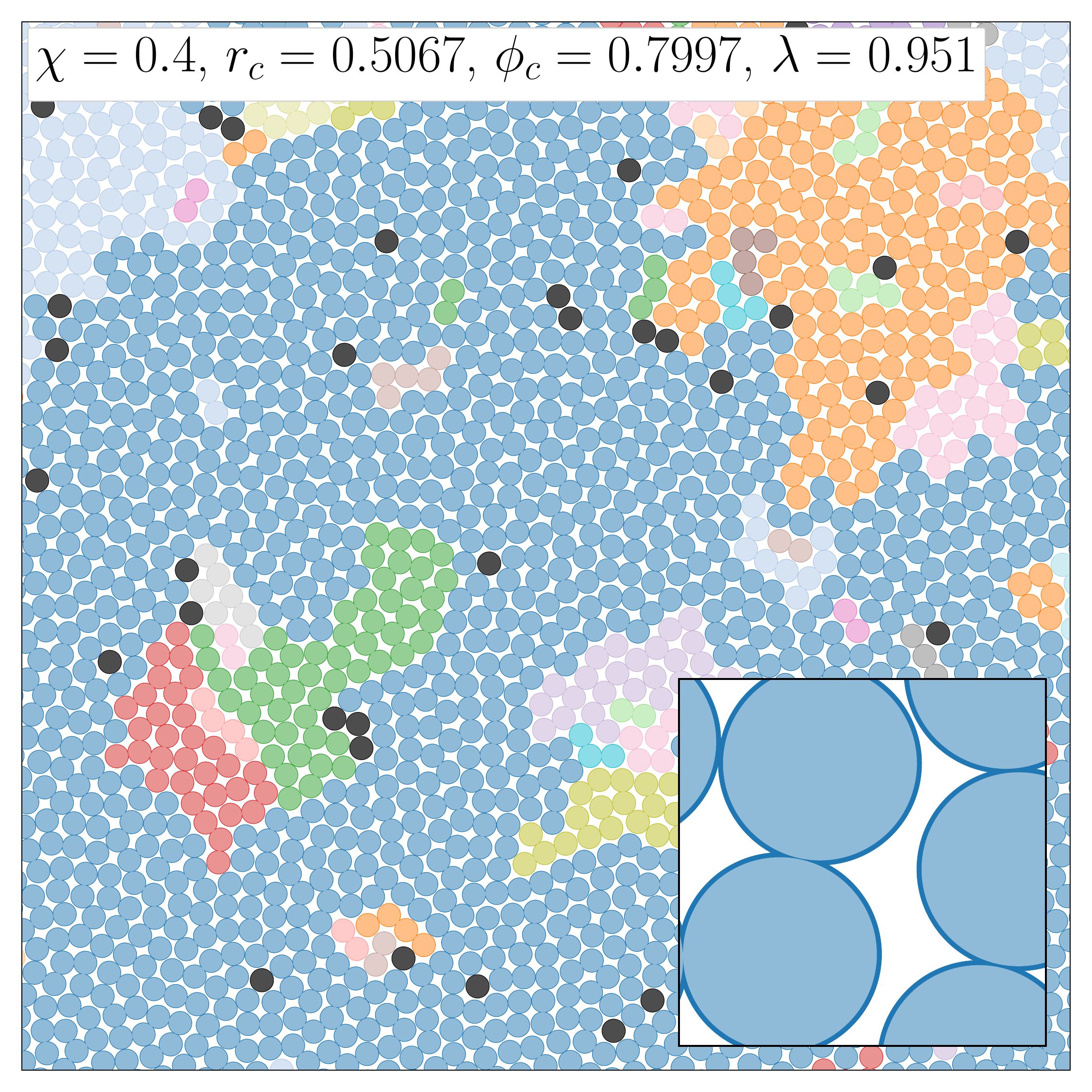}

\vspace{0.1em}

% chi = 0.45
\raisebox{0.30\textwidth}{\makebox[0pt][r]{\footnotesize (m)\hspace{0.4em}}}
\includegraphics[width=0.32\textwidth]{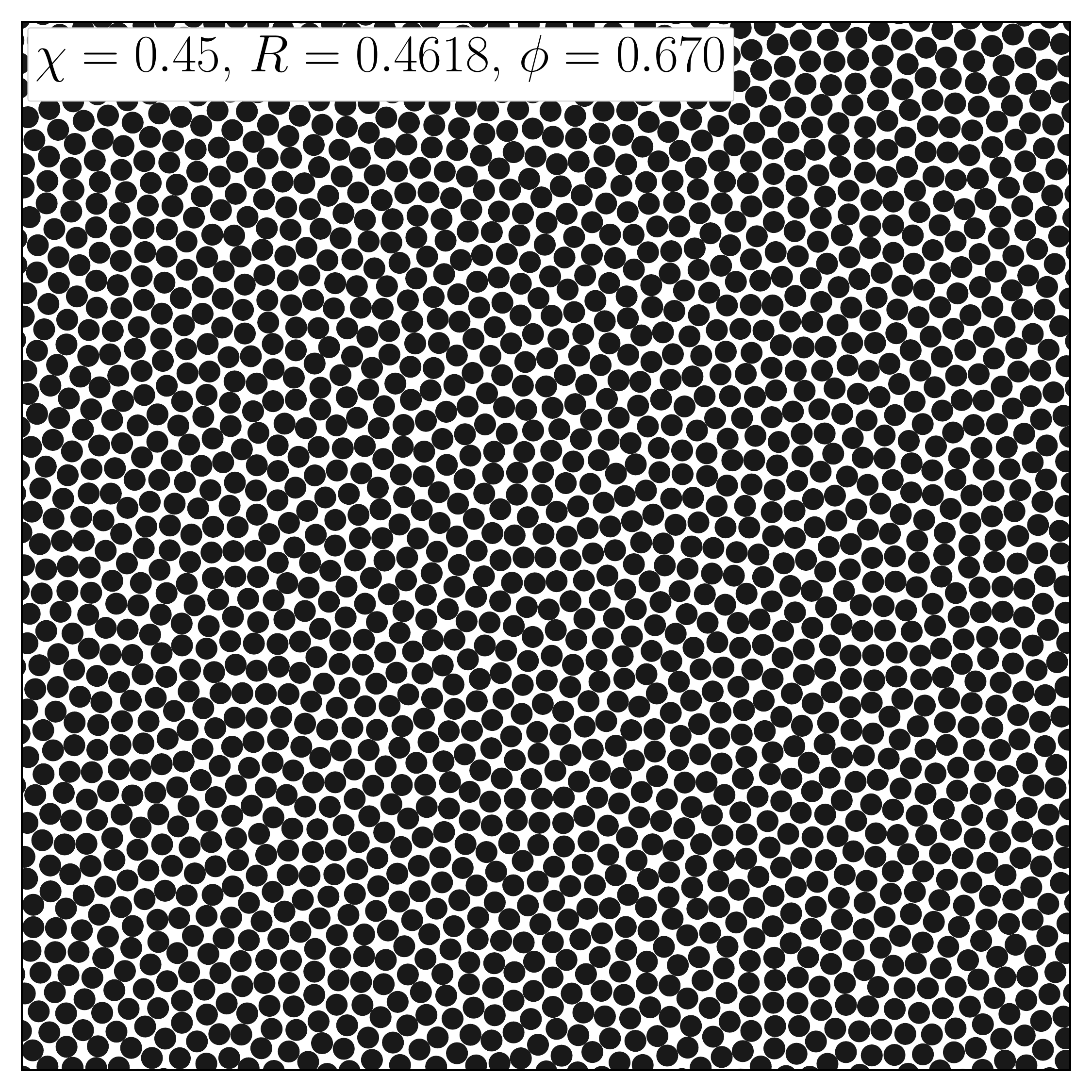}
\hspace{0.03\textwidth}
\raisebox{0.30\textwidth}{\makebox[0pt][r]{\footnotesize (n)\hspace{0.4em}}}
\includegraphics[width=0.32\textwidth]{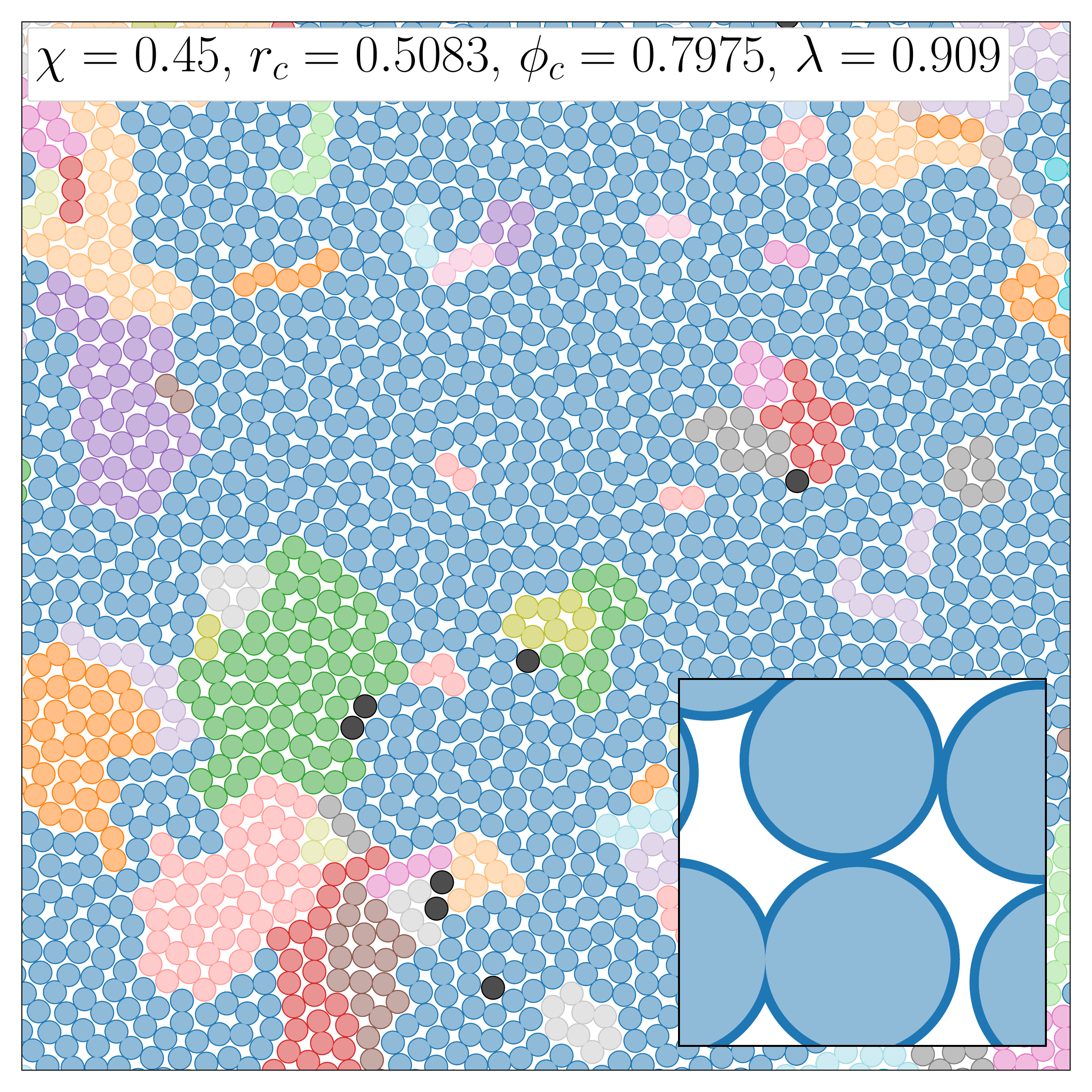}

\vspace{1.0em}

\caption{
Representative configurations of 2D ultradense SHU ground-state packings and their corresponding decorated configurations at $\phi_{\max}$ with $N=4000$, for $\chi=0.0025$, $0.10$, $0.20$, $0.30$, $0.35$, $0.40$, and $0.45$. Panels (a), (c), (e), (g), (i), (k), and (m) show the underlying packings as black disks of impenetrable-core radius $a_{\mathrm{core}}=\sigma/2$. Panels (b), (d), (f), (h), (j), (l), and (n) show the corresponding configurations decorated at selected radii near the finite-size median wrapping radii $r_c(4000)$ to illustrate concentric-shell percolation. The indicated $r_c(4000)$ and $\phi_c(4000)$ are ensemble-level values reported in Table III, with $\lambda_c=a_{\mathrm{core}}/r_c(4000)$; the radii used for visualization may differ slightly from these ensemble medians. The impenetrable cores are shown in a light shade and the penetrable shells in a darker shade of the same color. Distinct clusters are assigned unique colors, while isolated disks are shown in dark gray. At $\chi=0.0025$ and $0.10$, the finite-size median wrapping radii lie extremely close to the impenetrable-core radii, requiring negligible additional shell growth. For $\chi \geq 0.20$, finite penetrable shells are required, with the largest shell thickness occurring at $\chi=0.45$.
}

\label{fig:packings_percolation}
\end{figure*}

The prominence of the cusp is closely associated with the prevalence of contacting particle pairs. At \(\phi_{\max}\), the mean contact number per particle, \(Z(r=\sigma^{+})\), decreases monotonically from \(4.42\) to \(0.30\) as \(\chi\) increases from \(0.0025\) to \(0.45\) in two dimensions \cite{Kim2025}. Consistent with this reduction in contact density, the cusp becomes progressively less pronounced with increasing \(\chi\) (Fig.~\ref{fig:hv}), although it remains discernible at the largest \(\chi\) considered. The minimum-separation constraint therefore fixes the characteristic location of the feature, while its prominence reflects the contact statistics of the particular packing state. The decrease in contact number is accompanied by a monotonic reduction in \(\phi_{\max}\) (Table~\ref{table:phi_max}) and visibly larger interstitial voids in the corresponding configurations (Fig.~\ref{fig:packings_percolation}, left panels).

\begin{figure}[t]
    \centering
    \includegraphics[width=\columnwidth]{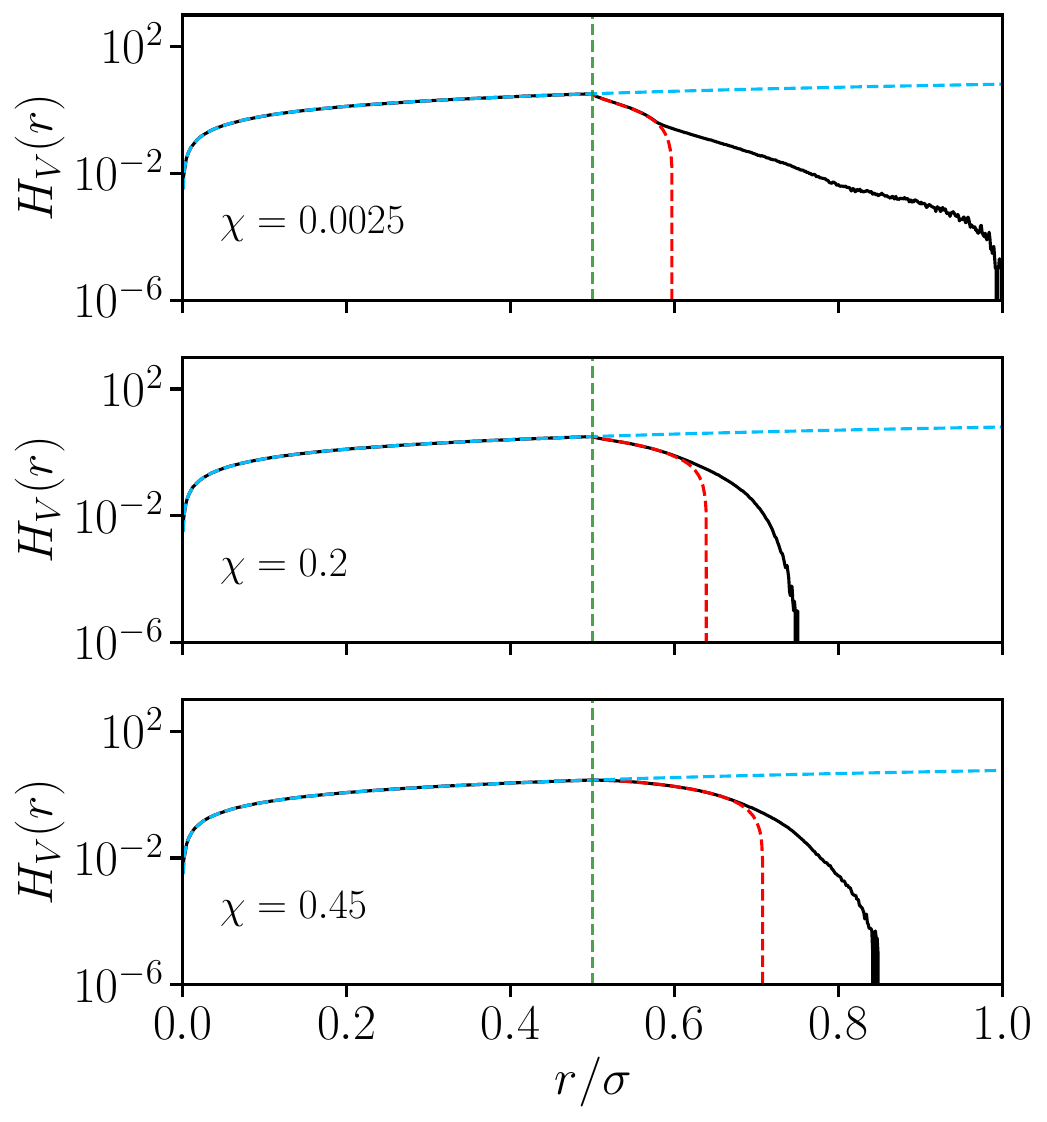}
    \caption{
    Void nearest-neighbor probability density function \(H_V(r)\) for 2D ultradense SHU ground-state packings at \(\phi_{\max}\), with \(N=400\) and \(\chi=0.0025\), \(0.20\), and \(0.45\), shown on logarithmic scales. The vertical green dashed line marks the soft-core disk radius, \(r=\sigma/2\). The blue and red dashed curves represent the upper and lower bounds from Eqs.~(\ref{eq:27}) and~(\ref{eq:28}), respectively.
    }
    \label{fig:hv_bounds}
\end{figure}

This latter trend concerns the bulk interstitial structure and need not track the far tail of the void distribution. In particular, the low-\(\chi\) polycrystalline state consists of densely packed, triangular-like grain interiors interspersed with comparatively rare, less densely packed grain-boundary regions [Fig.~\ref{fig:packings_percolation}(a)]. Consequently, a packing can contain predominantly small interstitial voids while still exhibiting rare, much larger voids associated with grain boundaries. This distinction is important when interpreting the fitted support parameter introduced below.

The cusp also weakens as the packing fraction is reduced below \(\phi_{\max}\). For sufficiently small \(\phi\), the feature at \(r=\sigma/2\) becomes difficult to distinguish from a smooth crossover. This behavior is consistent with a reduced population of contacting and near-contacting pairs. Thus, while \(r=\sigma/2\) remains the geometrically selected onset scale imposed by the minimum-separation constraint, the visibility of the associated feature depends on the packing state. Corresponding comparisons over the range of \(\phi\) examined are provided in the Supplemental Material \cite{SM}.

\begin{figure}[t]
    \centering
    \includegraphics[width=\columnwidth]{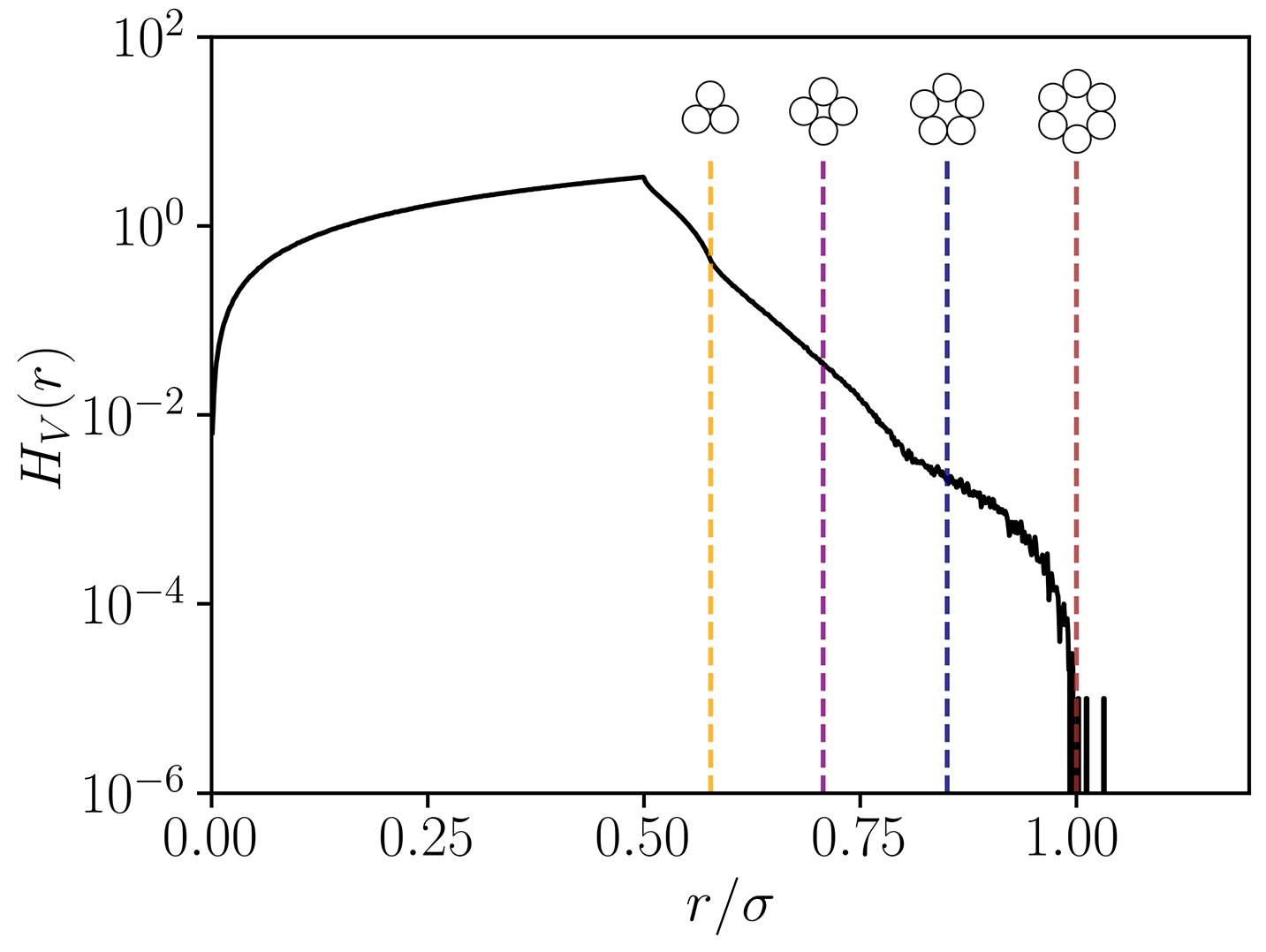}

    \caption{Geometric interpretation of the extended large-$r$ tail of the void nearest-neighbor probability density function $H_V(r)$ for 2D ultradense SHU ground-state packings at $\chi=0.0025$ and $\phi=0.86=\phi_{\max}$, with $N=400$. The logarithmic-scale plot reveals the extended tail of the numerical $H_V(r)$ in the polycrystalline ultradense SHU packings. The vertical dashed lines indicate characteristic center-to-hole distances for idealized three-, four-, five-, and six-particle arrangements: $r=\sigma/\sqrt{3}$, $\sigma/\sqrt{2}$, $\sigma/[2\sin(\pi/5)]$, and $\sigma$, respectively, with the corresponding ideal geometries illustrated above.}
    \label{fig:poly_geometries}
\end{figure}

We next compare the numerically determined \(H_V(r)\) with the rigorous bounds in Eqs.~(\ref{eq:27}) and~(\ref{eq:28}) as a consistency check and to assess the importance of higher-order correlations. Figure~\ref{fig:hv_bounds} shows three representative cases, \(\chi=0.0025\), \(0.20\), and \(0.45\), for the two-dimensional ultradense SHU ground-state packings; the corresponding results for the remaining values of \(\chi\) are provided in the Supplemental Material \cite{SM}. For \(r\leq\sigma/2\), the upper and lower bounds coincide with the exact result \(H_V(r)=\rho s_1(r)\), since the intersection term in Eq.~(\ref{eq:28}) vanishes in this regime. At larger \(r\), the lower bound increasingly departs from the numerical \(H_V(r)\), indicating that the two-point contribution alone is insufficient to account for the observed void nearest-neighbor distribution. Thus, the bounds provide a useful check on the numerical results while also demonstrating the increasing importance of higher-order correlations collectively in the intersection-volume expansion of Eqs.~(\ref{eq:19})--(\ref{eq:21}).

Although all of the ultradense SHU packings exhibit the disk-contact cusp at \(r=\sigma/2\), the \(\chi=0.0025\) case exhibits particularly well-resolved additional structural features in \(H_V(r)\), including a secondary cusp and distinct features in its tail. These features provide a particularly clear connection between the void nearest-neighbor distribution and characteristic local packing geometries associated with the polycrystalline structure (Figs.~\ref{fig:poly_cusps} and~\ref{fig:poly_geometries}). We therefore focus the remainder of this analysis on \(\chi=0.0025\).

%%%%%%%%%%%%%%%%%%%%%%%%%%%%%%%%%%
%===========================================================
% Packings and percolations: page 1
%===========================================================
\begin{figure*}[p]
\centering

% chi = 0.0025
\raisebox{0.30\textwidth}{\makebox[0pt][r]{\footnotesize (a)\hspace{0.4em}}}
\includegraphics[width=0.32\textwidth]{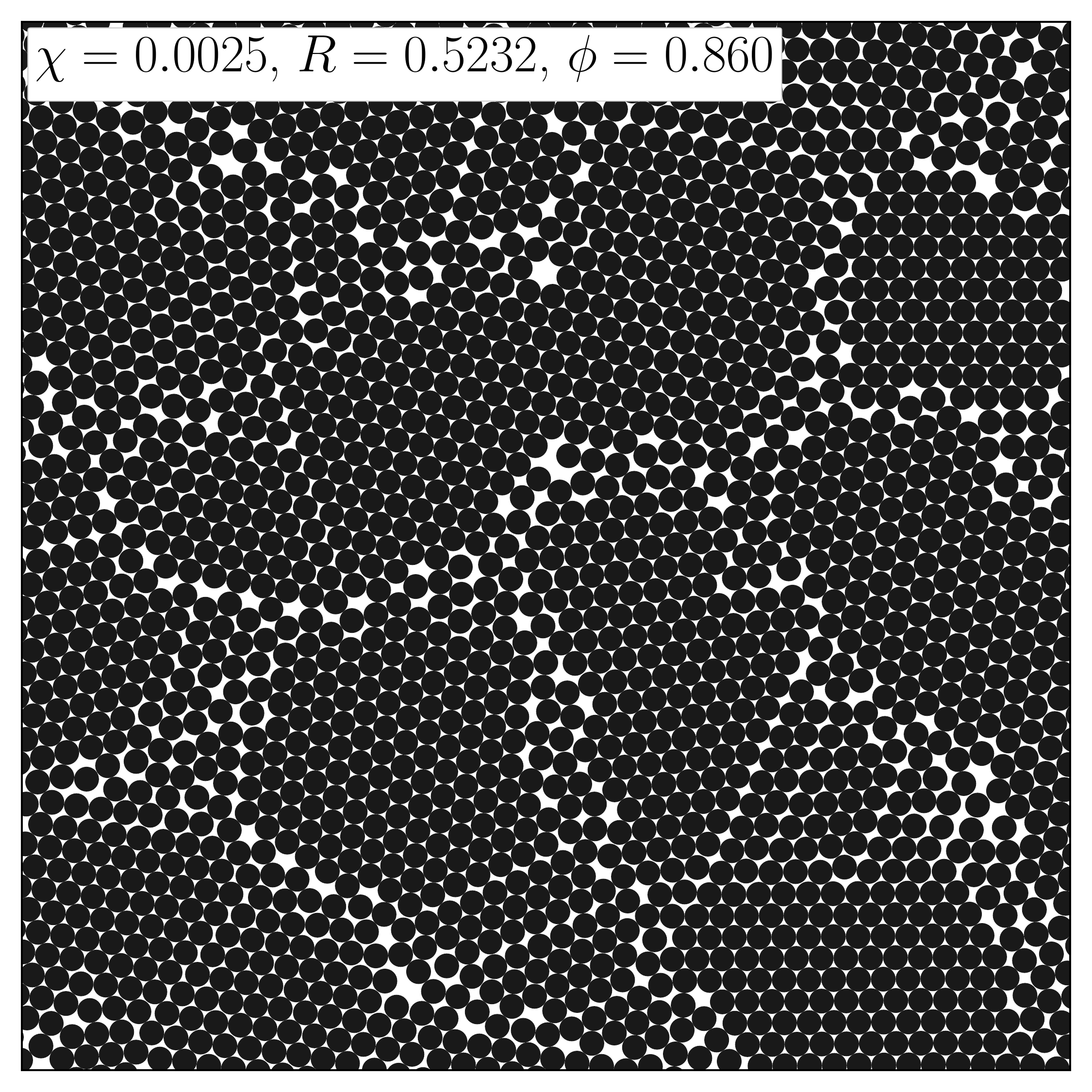}
\hspace{0.03\textwidth}
\raisebox{0.30\textwidth}{\makebox[0pt][r]{\footnotesize (b)\hspace{0.4em}}}
\includegraphics[width=0.32\textwidth]{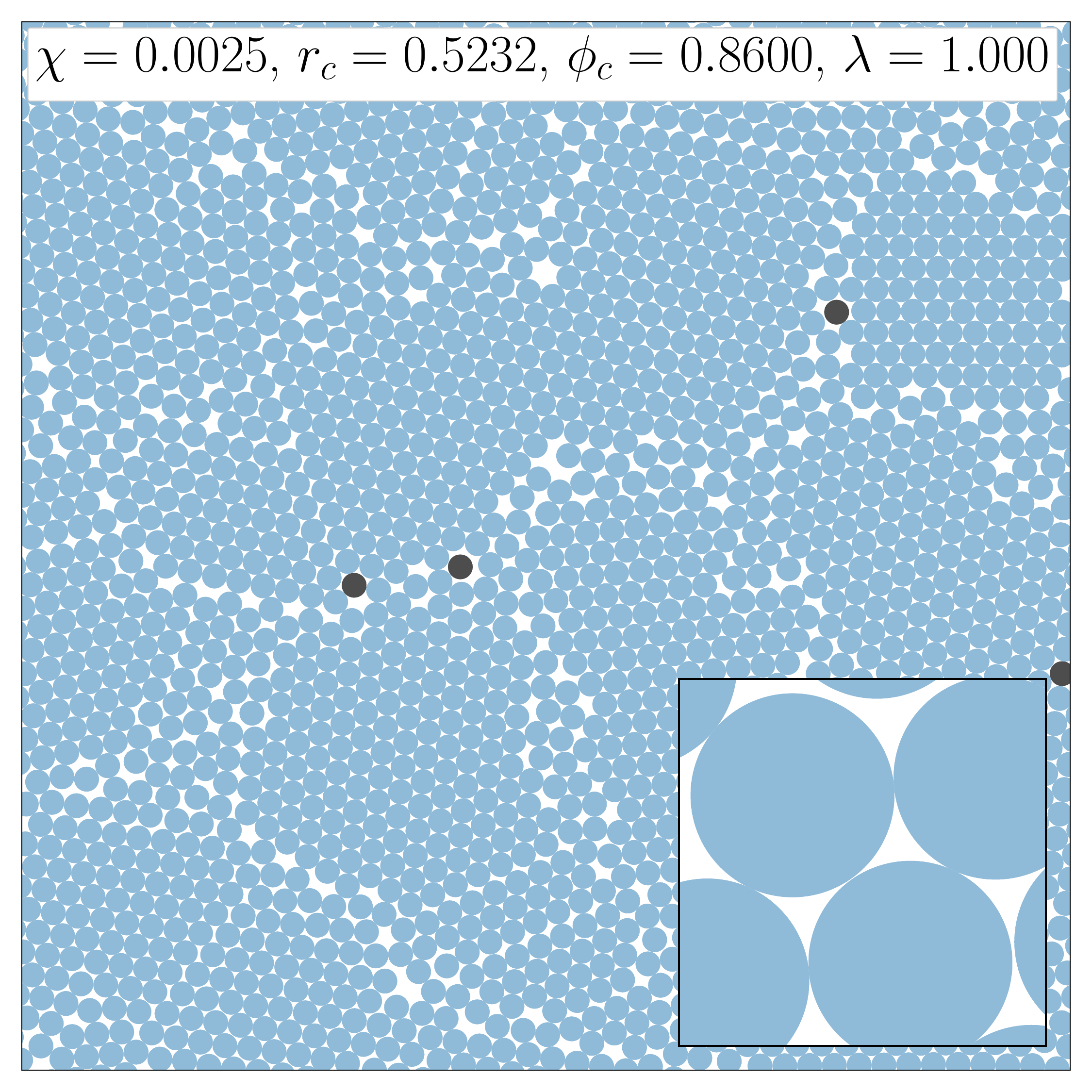}

\vspace{0.1em}

% chi = 0.10
\raisebox{0.30\textwidth}{\makebox[0pt][r]{\footnotesize (c)\hspace{0.4em}}}
\includegraphics[width=0.32\textwidth]{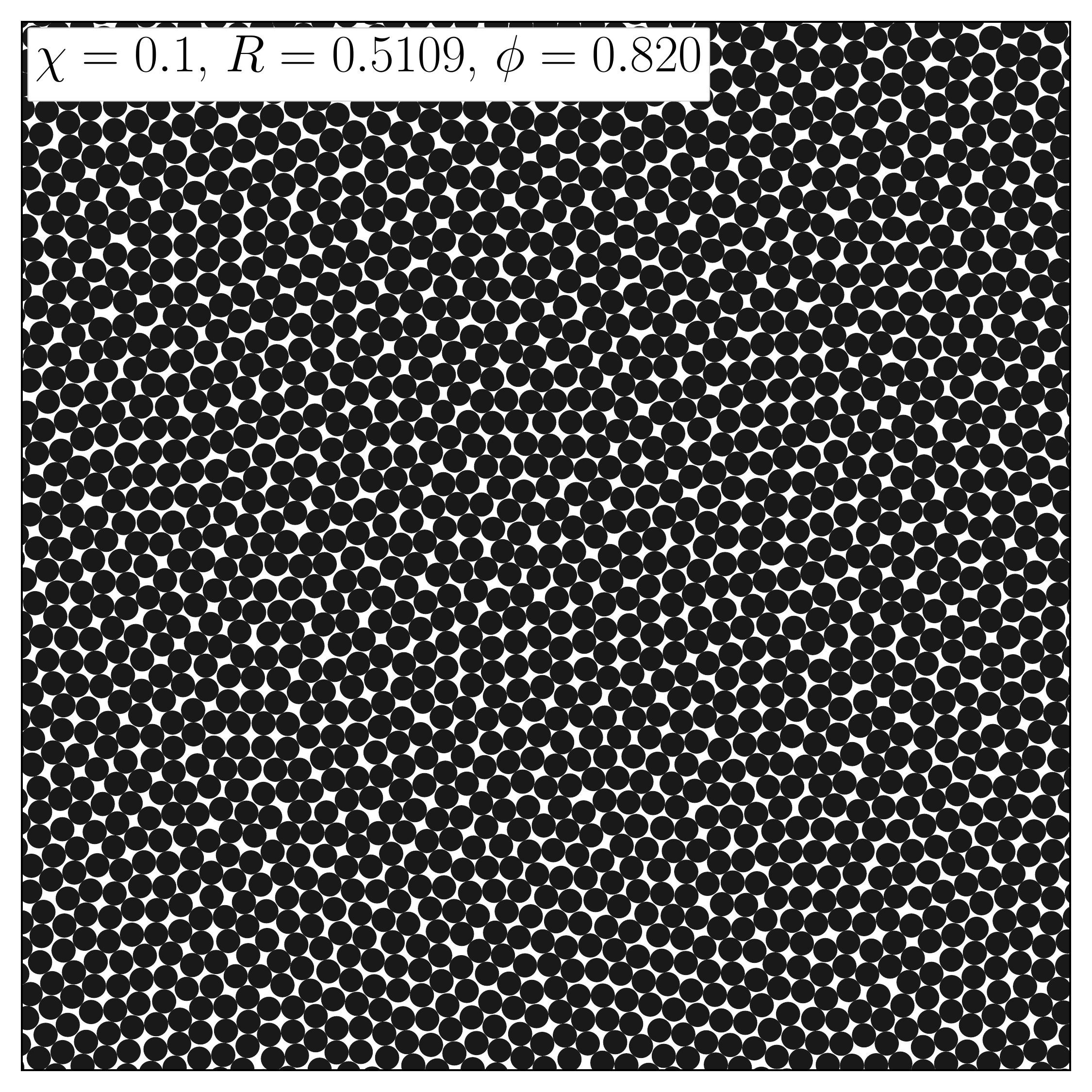}
\hspace{0.03\textwidth}
\raisebox{0.30\textwidth}{\makebox[0pt][r]{\footnotesize (d)\hspace{0.4em}}}
\includegraphics[width=0.32\textwidth]{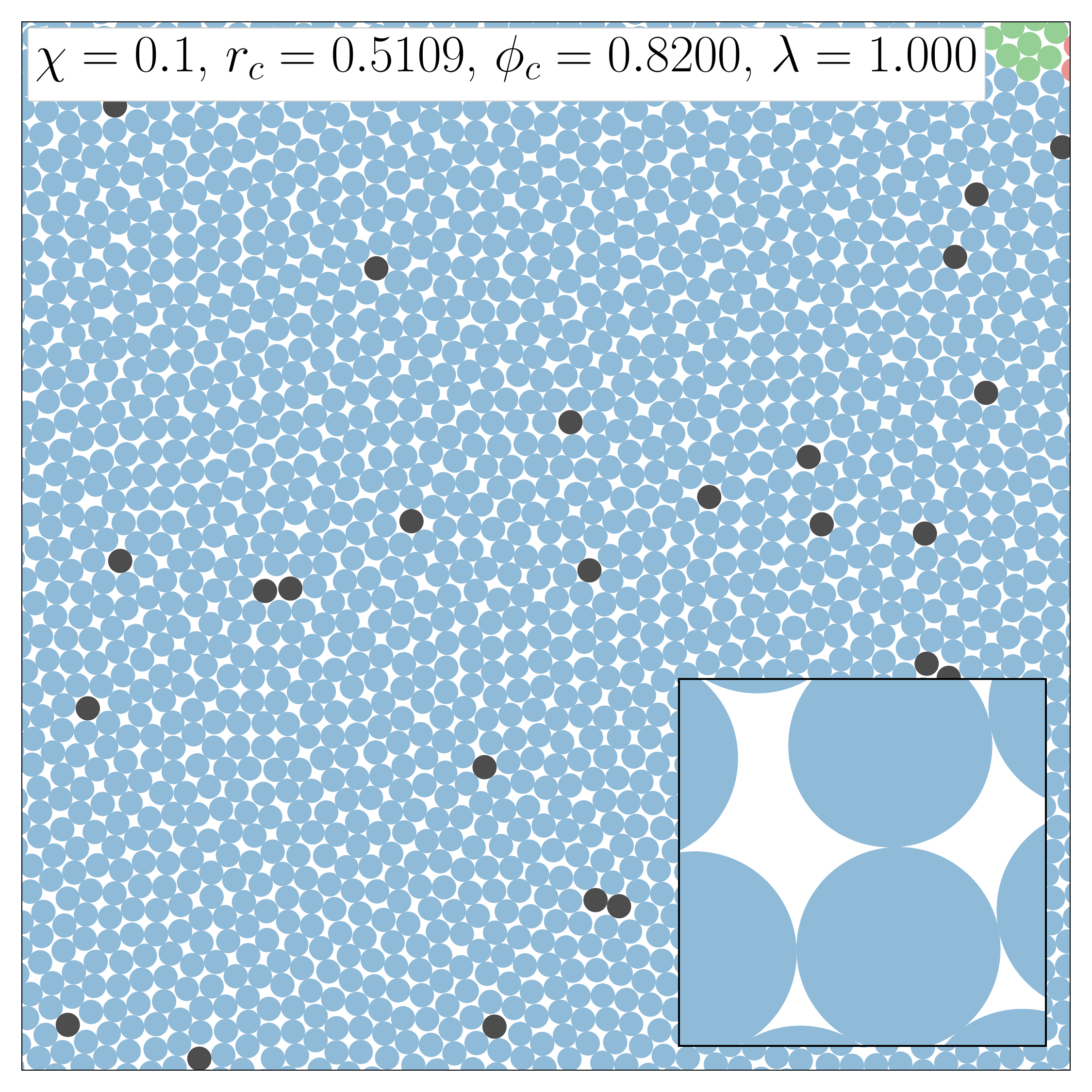}

\vspace{0.1em}

% chi = 0.20
\raisebox{0.30\textwidth}{\makebox[0pt][r]{\footnotesize (e)\hspace{0.4em}}}
\includegraphics[width=0.32\textwidth]{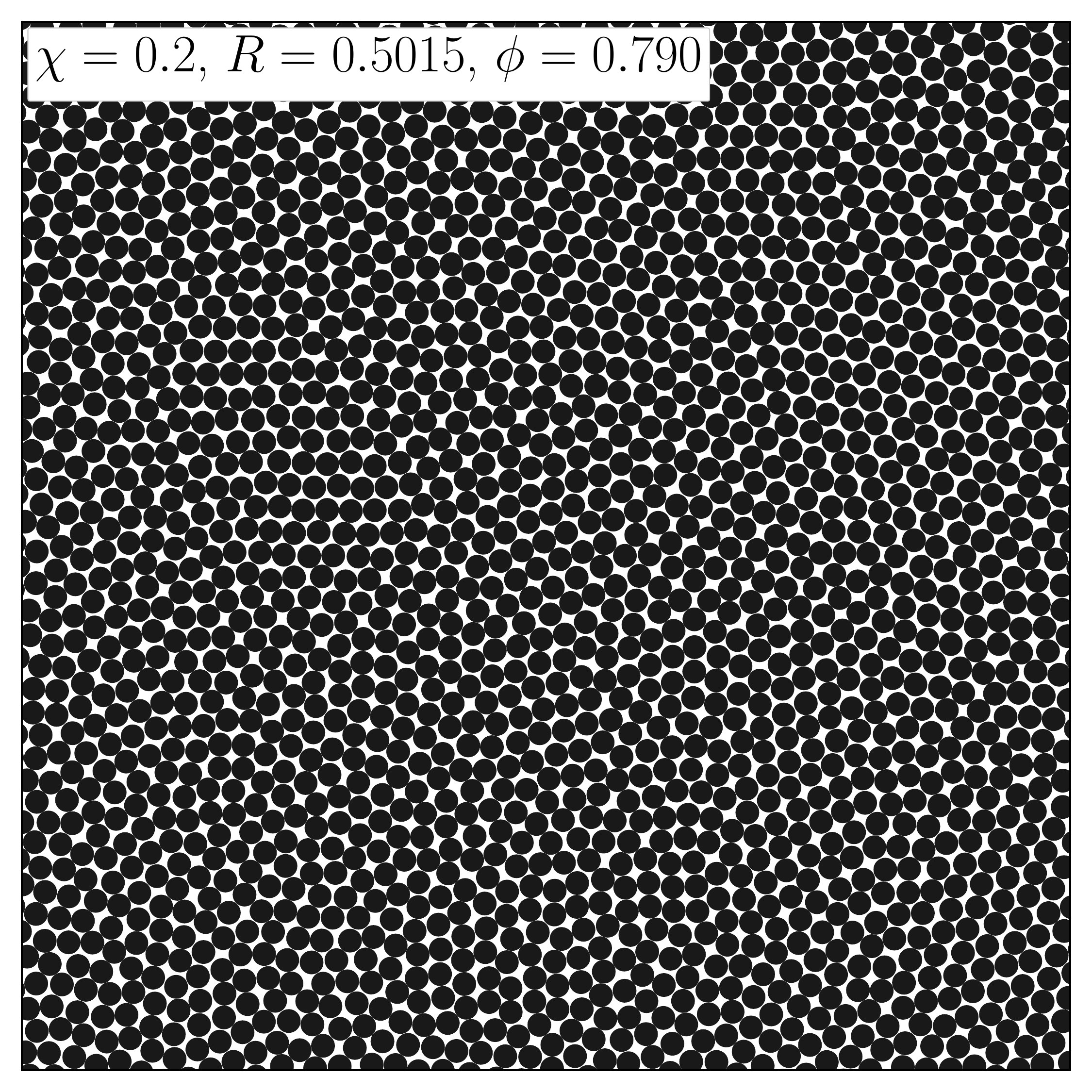}
\hspace{0.03\textwidth}
\raisebox{0.30\textwidth}{\makebox[0pt][r]{\footnotesize (f)\hspace{0.4em}}}
\includegraphics[width=0.32\textwidth]{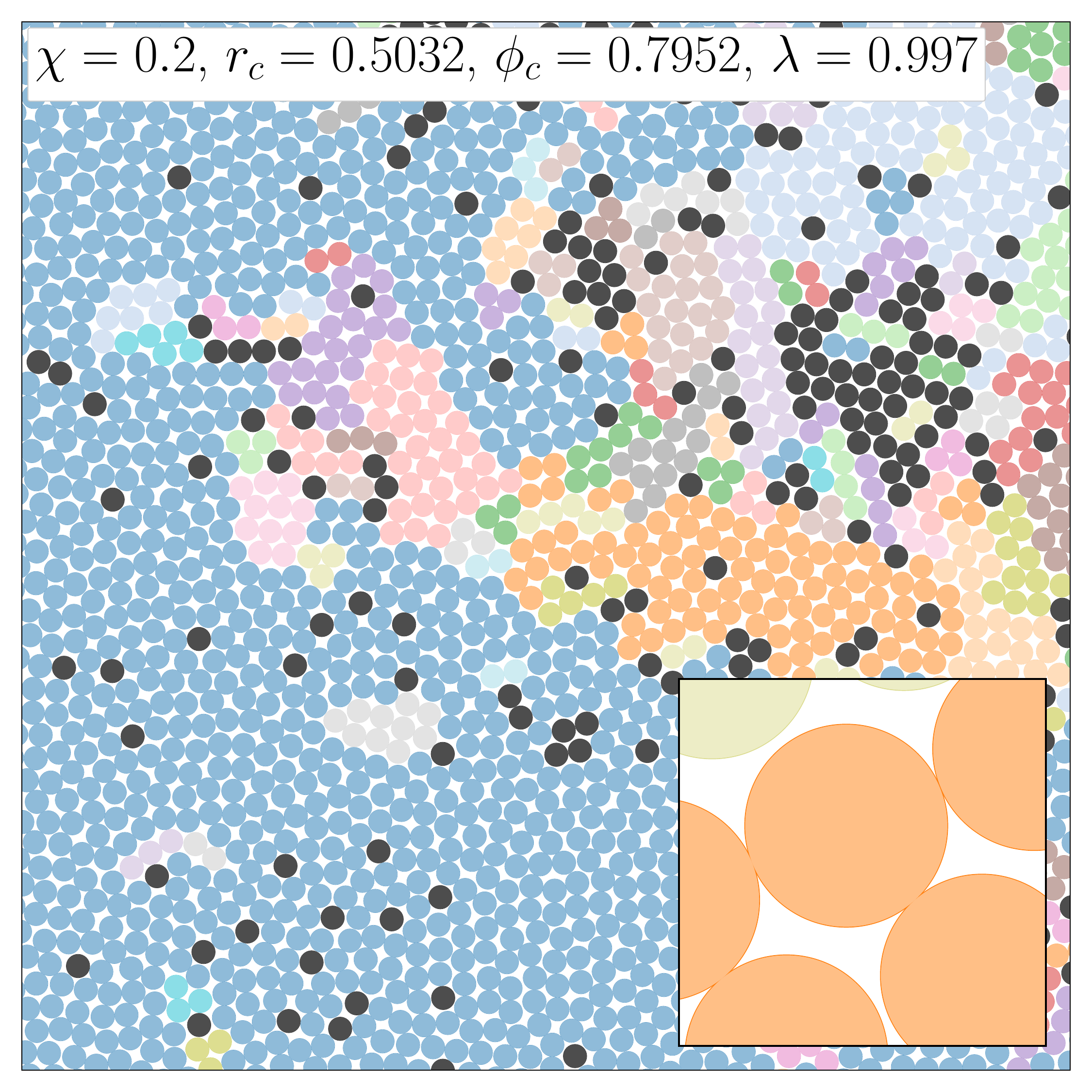}

\vspace{0.1em}

% chi = 0.30
\raisebox{0.30\textwidth}{\makebox[0pt][r]{\footnotesize (g)\hspace{0.4em}}}
\includegraphics[width=0.32\textwidth]{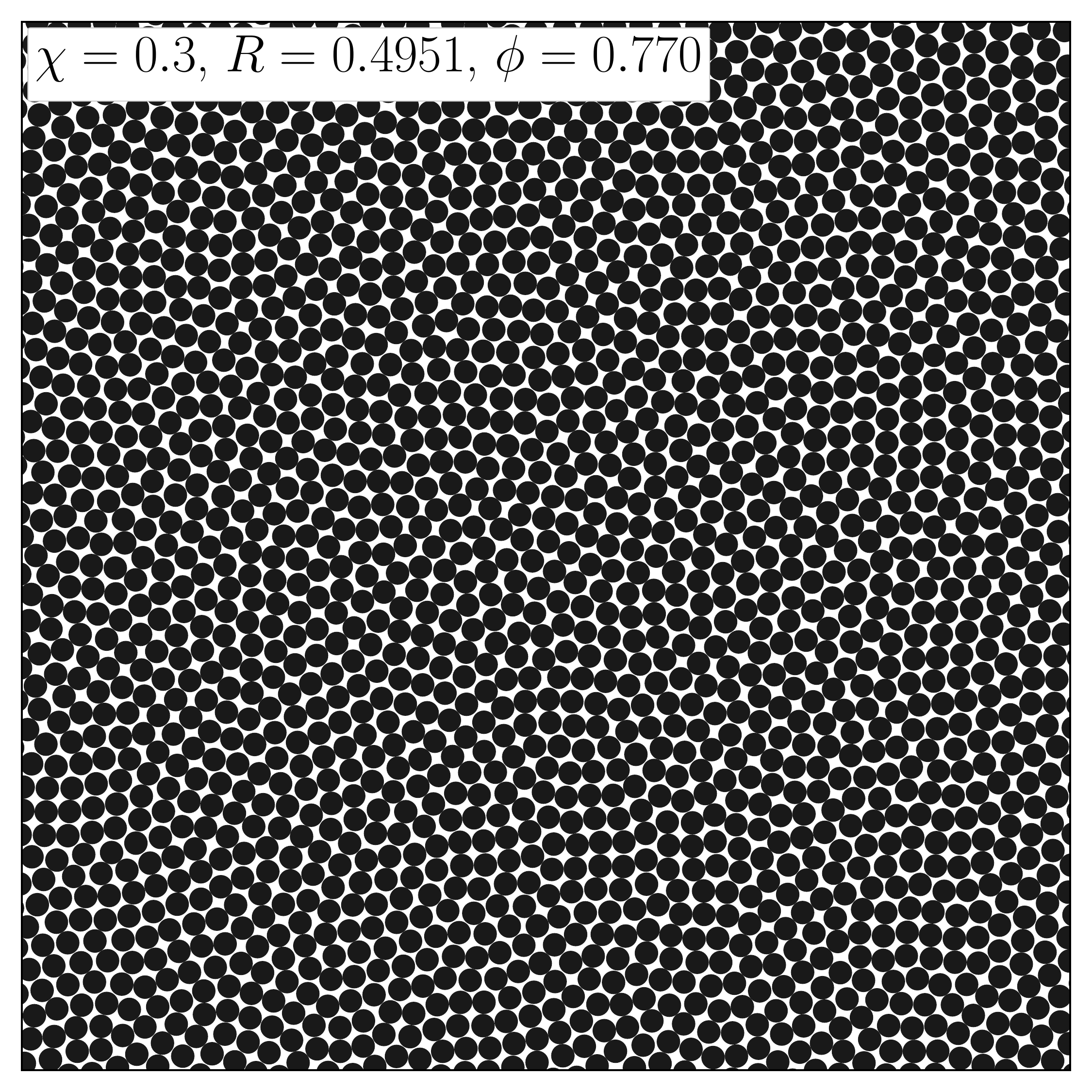}
\hspace{0.03\textwidth}
\raisebox{0.30\textwidth}{\makebox[0pt][r]{\footnotesize (h)\hspace{0.4em}}}
\includegraphics[width=0.32\textwidth]{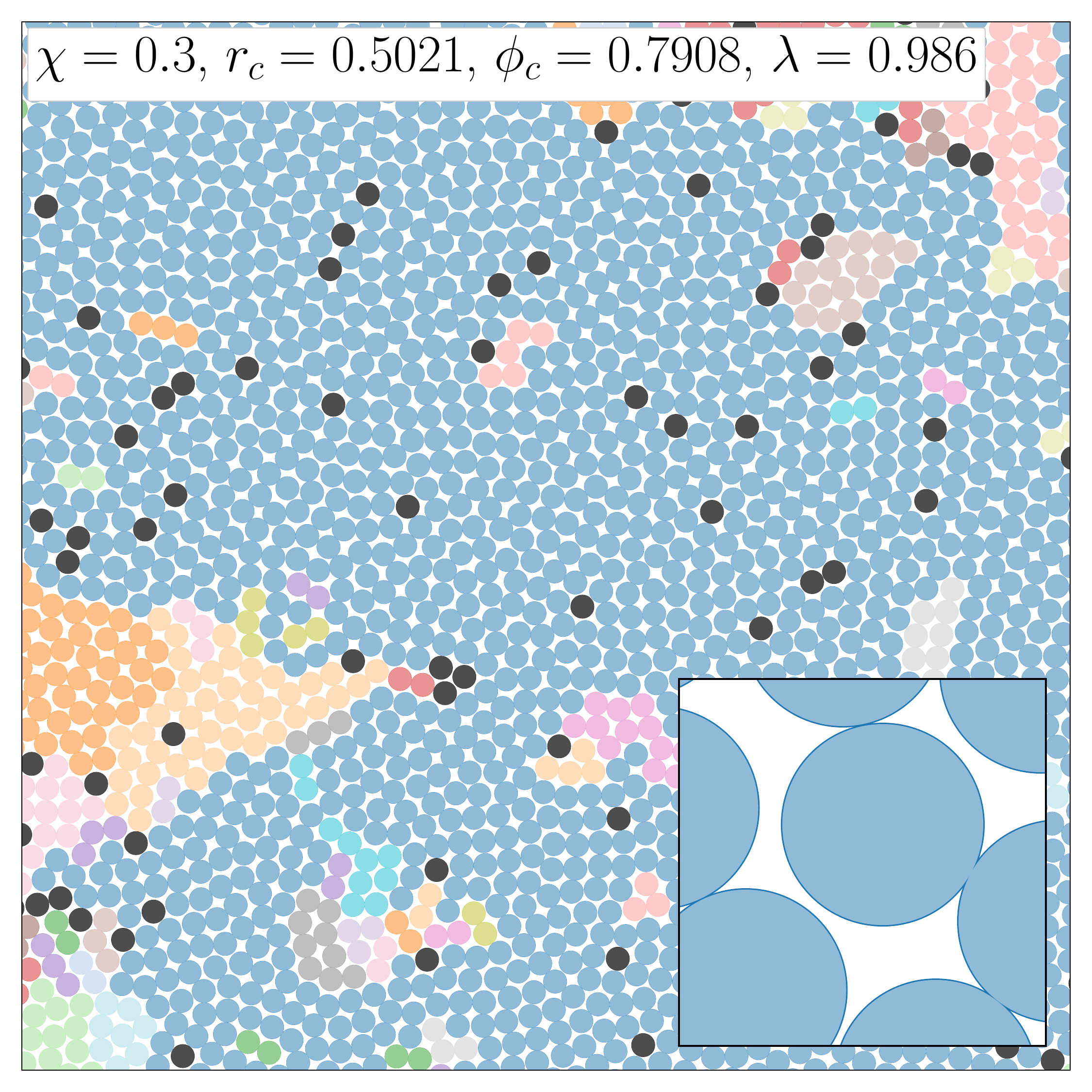}

\end{figure*}

%===========================================================
% Packings and percolations: page 2
%===========================================================

The need for higher-order structural information is particularly evident in this regime, where the ultradense SHU ground states consist of locally ordered crystalline grains separated by grain boundaries [Fig.~\ref{fig:packings_percolation}(a)], consistent with the polycrystalline structure characterized in recent work \cite{Vanoni2026_polycrystalline}. In particular, the state at \(\phi=0.86=\phi_{\max}\) lies within the high-packing-fraction polycrystalline regime identified in that study. Here, we examine how this local crystalline order is reflected in the void nearest-neighbor distribution. In addition to the first cusp at \(r=\sigma/2\), \(H_V(r)\) exhibits a second, weaker cusp at \(r=\sigma/\sqrt{3}\) (Fig.~\ref{fig:poly_cusps}). This distance coincides with the circumradius of an equilateral triangular void formed by three mutually contacting disks and therefore provides a natural geometric reference scale for the locally triangular order within the grains.

The corresponding \(H_V(r)\) for a perfect triangular lattice provides a particularly useful reference. In that lattice, \(H_V(r)\) exhibits the disk-contact cusp at \(r=\sigma/2\) and then decreases monotonically to zero at \(r=\sigma/\sqrt{3}\), the maximum hole radius permitted by the lattice geometry (Fig.~\ref{fig:poly_cusps}). The polycrystalline SHU packing follows similar behavior over much of this range, but develops the additional feature at \(r=\sigma/\sqrt{3}\) and retains a nonzero tail for \(r>\sigma/\sqrt{3}\) (Fig.~\ref{fig:poly_cusps}). The probability weight beyond the triangular-lattice cutoff therefore reflects local environments that depart from ideal triangular packing, particularly those associated with the grain-boundary regions.

Grain boundaries generate a continuous family of distorted local environments as neighboring crystalline domains accommodate differences in orientation and position [Fig.~\ref{fig:packings_percolation}(a)]. Rather than assigning these voids to sharply defined polygonal classes, we use several idealized local geometries as reference scales for interpreting the structure of the \(H_V(r)\) tail. For example, an ideal square arrangement of four neighboring particles gives a center-to-hole distance \(r=\sigma/\sqrt{2}\), while regular five- and sixfold arrangements give the characteristic distances \(r=\sigma/[2\sin(\pi/5)]\) and \(r=\sigma\), respectively (Fig.~\ref{fig:poly_geometries}). Distorted square-, parallelogram-, and higher-coordination environments can populate a continuous range around these idealized values. These characteristic radii should therefore be regarded as geometric guides rather than as evidence that the actual local environments form exact regular polygons. In this sense, the structure of the tail provides a direct signature of the heterogeneous local geometries introduced by the polycrystalline grain structure.

%%%%%%%%%%%%%%%%%%%%%%%%%%%%
\subsection{Piecewise analytical approximation for \(H_V(r)\)}
\label{sec:hv_approx}

The numerical \(H_V(r)\) contains local nonanalytic features associated with particular packing geometries, as discussed in Sec.~\ref{sec:void_statistics}. For analytical purposes, however, it is useful to have a compact closed-form representation of the overall distribution rather than a discrete set of numerical data. We therefore construct a low-dimensional piecewise approximation that retains the exact small-\(r\) result and provides a tractable representation of the numerical distribution for \(r>\sigma/2\). The aim is not to reproduce every cusp or motif-associated feature, but to capture the dominant shape and tail of \(H_V(r)\) in a form that can be manipulated analytically.

At a general level, let \(r_{\max}\) denote the upper edge of the compact support of the distribution represented by the ansatz. For the exact thermodynamic distribution, this support edge would coincide with the bounded-hole radius \(r_{\mathrm{hole}}\) introduced above. Consistent with the bounded-hole property of SHU systems \cite{Zhang2017_holes,Ghosh2018,Middlemas2020Nearest}, we consider a piecewise representation that preserves the exact hard-core behavior and employs a Pad\'e-type approximation beyond contact.

For \(r\leq\sigma/2\), the minimum-separation constraint prevents overlap of the exclusion disks, giving the exact result
\begin{equation}
H_V(r)=\rho s_1(r),
\quad r\leq\sigma/2,
\label{eq:hv_core}
\end{equation}
where \(s_1(r)=2\pi^{d/2}r^{d-1}/\Gamma(d/2)\) is the surface area of a \(d\)-dimensional sphere of radius \(r\). In two dimensions, the exact contact value is therefore
\begin{equation}
H_c\equiv H_V(\sigma/2)=\pi\rho\sigma.
\label{eq:hv_contact}
\end{equation}

For the approximate branch beyond contact, we adopt a compact-support ansatz consisting of an algebraic cutoff factor multiplied by the exponential of a rational function. Specifically, we choose a $[1/1]$ Pad\'e-type representation,
\begin{equation}
H_V(r)=\frac{1}{\sigma}(\frac{r_{\max}-r}{\sigma})^\gamma
\exp\!\left[\frac{a_0+a_1r}{1+br}\right],
\quad \sigma/2<r<r_{\max}.
\label{eq:hv_pade_original}
\end{equation}

The algebraic factor controls vanishing of the distribution at the upper support edge, while the rational-exponential factor governs the overall shape. In this initial parameterization, the contact value is not explicitly constrained. We therefore use the exact contact value $H_c$ to eliminate one independent parameter, ensuring continuity at contact by construction. Let
\begin{equation}
a=\frac{\sigma}{2},\qquad
\ell=r_{\max}-a,\qquad
t=\frac{r-a}{\ell},
\label{eq:hv_scaled_coordinate}
\end{equation}
so that $0<t<1$ in the approximate branch. The rational exponent admits the exact decomposition
\begin{equation}
\frac{a_0+a_1r}{1+br}
=
\frac{a_0+a_1a}{1+ba}
+\frac{ut}{1+vt},
\label{eq:hv_pade_reparam}
\end{equation}
where
\begin{equation}
u=\frac{\ell(a_1-ba_0)}{(1+ba)^2},
\qquad
v=\frac{b\ell}{1+ba}.
\label{eq:hv_uv_def}
\end{equation}

The constant term in Eq.~(\ref{eq:hv_pade_reparam}) can be absorbed into the overall amplitude, while the remaining rational term vanishes at contact. Using the dimensionless coordinate $t$, the approximate branch becomes
\begin{equation}
H_V(r)=A(1-t)^\gamma
\exp\!\left(\frac{ut}{1+vt}\right),
\label{eq:hv_pade_intermediate}
\end{equation}
where
\begin{equation}
A=
\frac{1}{\sigma}
\left(\frac{\ell}{\sigma}\right)^\gamma
\exp\!\left(\frac{a_0+a_1a}{1+ba}\right).
\end{equation}

At contact, $t=0$, so continuity with the exact hard-core branch fixes $A=H_c=\pi\rho\sigma$. This eliminates one independent amplitude parameter and yields the contact-constrained piecewise approximation
\begin{equation}
H_V(r)=
\begin{cases}
\rho s_1(r),
& r\leq\sigma/2,\\[2mm]
\displaystyle
H_c(1-t)^\gamma
\exp\!\left(\frac{ut}{1+vt}\right),
& \sigma/2<r<r_{\max},\\[3mm]
0,
& r\geq r_{\max},
\end{cases}
\label{eq:hv_model}
\end{equation}
where $\gamma$, $u$, and $v$ are the three independent parameters. Equivalently, for $\sigma/2<r<r_{\max}$,
\begin{equation}
\ln H_V(r)
=
\ln H_c+\gamma\ln(1-t)
+\frac{ut}{1+vt}.
\label{eq:hv_pade_log}
\end{equation}

By construction, the approximation satisfies contact continuity identically
\begin{equation}
\lim_{r\to a^+}H_V(r)
=H_c
=\lim_{r\to a^-}H_V(r).
\label{eq:hv_contact_continuity}
\end{equation}

In particular, the approximation is continuous at contact, but its analytic upper branch does not reproduce the physical contact cusp or its local derivatives exactly. The near-contact expansion identifies the parameter combinations that control the local shape
\begin{equation}
\ln\frac{H_V(r)}{H_c}
=
(u-\gamma)t
-\left(uv+\frac{\gamma}{2}\right)t^2
+O(t^3).
\label{eq:hv_contact_expansion}
\end{equation}

Thus, the initial logarithmic slope and quadratic coefficient depend on $u-\gamma$ and $uv+\gamma/2$, respectively, allowing different parameter combinations to produce similar local profiles. At the opposite end of the approximate branch, we impose the structural conditions $\gamma\geq1$ and $v>-1$. The latter keeps the denominator $1+vt$ strictly positive throughout the fitting interval, ensuring a finite, positive exponential factor, while the former excludes an infinite-slope singularity at the upper support edge. Specifically, as $r\to r_{\max}^{-}$,
\begin{equation}
H_V(r)\sim
H_c\exp\!\left(\frac{u}{1+v}\right)
\left(\frac{r_{\max}-r}{\ell}\right)^\gamma.
\label{eq:hv_edge_asymptotic}
\end{equation}
It follows that
\begin{equation}
\frac{dH_V}{dr}\sim
-\frac{\gamma H_c}{\ell}
\exp\!\left(\frac{u}{1+v}\right)
\left(\frac{r_{\max}-r}{\ell}\right)^{\gamma-1}.
\label{eq:hv_edge_derivative}
\end{equation}
Accordingly, for $\gamma>0$,
\begin{equation}
\lim_{r\to r_{\max}^{-}}\frac{dH_V}{dr}
=
\begin{cases}
-\infty,
& 0<\gamma<1,\\[2mm]
\displaystyle
-\frac{H_c}{\ell}
\exp\!\left(\frac{u}{1+v}\right),
& \gamma=1,\\[3mm]
0,
& \gamma>1.
\end{cases}
\label{eq:hv_edge_cases}
\end{equation}

Thus, although $0<\gamma<1$ still guarantees that $H_V(r)$ vanishes continuously at the support edge, it produces a divergent negative terminal slope. By restricting $\gamma\geq1$, we exclude this singular behavior and retain either a finite nonzero terminal slope ($\gamma=1$) or a horizontal termination ($\gamma>1$). In both cases,
\begin{equation}
\lim_{r\to r_{\max}^{-}}H_V(r)=0.
\label{eq:hv_edge_zero}
\end{equation}

The restriction $\gamma\geq1$ is therefore a regularity condition adopted for the analytical approximation, rather than a consequence of compact support alone. Importantly, while these results describe the analytical termination of the ansatz, they do not establish the asymptotic behavior of the thermodynamic SHU ensemble.

The contact constraint reduces the number of independent parameters in the approximate branch from four to three, namely \(\gamma\), \(u\), and \(v\), while preserving the rational-exponential flexibility of the original \([1/1]\) Pad\'e representation. These three parameters, together with the support cutoff, are determined jointly from the numerical data, without assigning independent physical interpretations to their individual values.

Although probability normalization provides an additional constraint, we do not impose it during fitting. From Eqs.~(\ref{eq:14}) and (\ref{eq:17}), the exact void nearest-neighbor density satisfies $\int_0^\infty H_V(r)\,dr=1$. For the three branches of Eq.~(\ref{eq:hv_model}), this condition becomes
\begin{align}
1={}&
\underbrace{\int_0^a \rho s_1(r)\,dr}_{\displaystyle \phi}
\nonumber\\
&+\underbrace{\int_a^{r_{\max}}H_V(r)\,dr}
_{\displaystyle \text{Pad\'e branch}}
+\underbrace{\int_{r_{\max}}^\infty 0\,dr}
_{\displaystyle 0}.
\label{eq:hv_normalization_parts}
\end{align}

Since the exact first branch contributes $\phi=\pi\rho a^2$ and the third branch vanishes, the intermediate Pad\'e branch must contribute $1-\phi$. Substituting its analytical form and using $t=(r-a)/\ell$, with $dr=\ell\,dt$, gives
\begin{equation}
\ell H_c\int_0^1
(1-t)^\gamma
\exp\!\left(\frac{ut}{1+vt}\right)\,dt
=1-\phi.
\label{eq:hv_normalization_constraint}
\end{equation}

For fixed $\gamma$, $v$, and $r_{\max}$, this condition uniquely determines $u$, since the left-hand side is strictly increasing in $u$. Here, we instead fit $u$ independently and assess normalization afterward through
\begin{equation}
\Delta_{\mathrm{norm}}
=
\phi -1 +
\ell H_c\int_0^1
(1-t)^\gamma
\exp\!\left(\frac{ut}{1+vt}\right)\,dt
,
\label{eq:hv_delta_norm}
\end{equation}
and the relative tail-mass error
\begin{equation}
\epsilon_{\mathrm{tail}} = \frac{\Delta_{\mathrm{norm}}}{1-\phi}.
\label{eq:hv_tail_error}
\end{equation}

These quantities quantify the integrated probability discrepancy of the fitted representation without modifying the fitting objective.

For the numerical fits, we use the logarithmic form in Eq.~(\ref{eq:hv_pade_log}). Because $H_V(r)$ spans several orders of magnitude, we minimize the weighted logarithmic objective
\begin{equation}
\mathcal{J} = \sum_i H_V(r_i) \left[\ln H_V(r_i)-\ln f(r_i)\right]^2,
\label{eq:hv_fit_objective_half}
\end{equation}
where $f(r)$ denotes the contact-constrained approximation in Eq.~(\ref{eq:hv_model}). This weighting emphasizes the main body of the distribution while retaining logarithmic sensitivity to the tail. The fitting data are restricted to $r_i/\sigma\geq0.498$ and numerical values $H_V(r_i)>10^{-4}$, excluding zero-count and poorly resolved low-amplitude bins.

\begin{figure}
\centering
\includegraphics[width=\columnwidth]{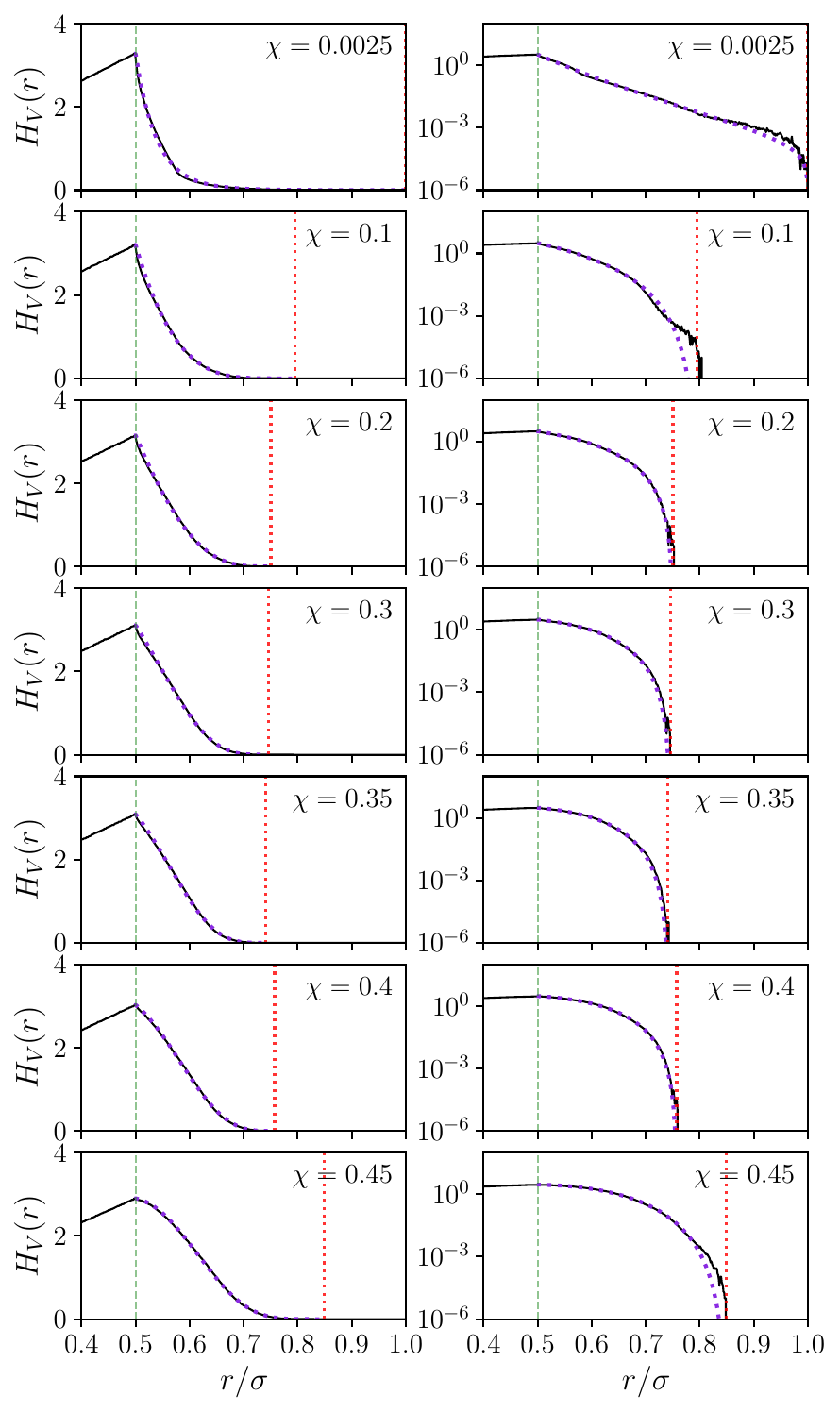}

\caption{Numerical void nearest-neighbor probability density functions $H_V(r)$ (black solid curves) and their contact-constrained $[1/1]$ Pad\'e approximations (purple dashed curves) for the 2D ultradense SHU disk packings at $\phi_{\max}$ with $N=400$, for $\chi=0.0025$, $0.10$, $0.20$, $0.30$, $0.35$, $0.40$, and $0.45$. The left and right columns show the same distributions on linear and logarithmic vertical scales, respectively. The green dashed vertical lines indicate the hard-core contact distance $r=\sigma/2$, while the red dotted vertical lines mark the effective support cutoffs $r_{\max}^{\mathrm{fit}}$ used in the approximations. For $\chi=0.0025$, the cutoff $r_{\max}^{\mathrm{fit}}/\sigma=1.00$ is motivated by the idealized hexagonal defect geometry, rather than independently extrapolated from the numerical tail.}
\label{fig:hv_fit_comb}
\end{figure}

The resulting fit parameters are summarized in Table~\ref{table:hv_fit}, and the corresponding approximations are compared with the numerical $H_V(r)$ in Fig.~\ref{fig:hv_fit_comb}. We denote the effective support cutoff by $r_{\max}^{\mathrm{fit}}$, distinguishing it from the generic support edge $r_{\max}$ introduced above. For $\chi\geq0.10$, this cutoff is fitted jointly with $\gamma$, $u$, and $v$. For $\chi=0.0025$, we impose $r_{\max}^{\mathrm{fit}}/\sigma\leq1$, motivated by the hole radius of an idealized hexagonal defect; the fit reaches this upper bound. This restriction is a modeling choice and does not exclude larger holes arising from other defects or ensemble realizations. Accordingly, the fitted cutoffs are not identified with the thermodynamic maximum-hole radius $r_{\mathrm{hole}}$, whose determination would require a separate finite-size and rare-event analysis.

\begin{table*}[t]
\centering
\caption{Parameters of the contact-constrained $[1/1]$ Pad\'e representation of $H_V(r)$ for the 2D ultradense SHU disk packings at $\phi_{\max}$. The quantity $r_{\max}^{\mathrm{fit}}$ denotes the effective support cutoff used in the approximation. For $\chi\geq0.10$, it is determined from the finite numerical distributions, whereas for $\chi=0.0025$ the value $r_{\max}^{\mathrm{fit}}/\sigma=1$ is set by the upper bound motivated by the idealized hexagonal defect geometry. None of these cutoffs is identified with the thermodynamic maximum-hole radius $r_{\mathrm{hole}}$ of the ensemble. The normalization discrepancy is defined as $\Delta_{\mathrm{norm}}= \int_0^\infty H_V^{\mathrm{fit}}(r)\,dr-1$, and the relative tail-mass error is $\epsilon_{\mathrm{tail}}= \Delta_{\mathrm{norm}}/(1-\phi)$, reported as a percentage. Normalization is not imposed during fitting.}
\label{table:hv_fit}
\setlength{\tabcolsep}{10pt}
\begin{tabular}{c c c c c c c}
\hline\hline
$\chi$ & $\gamma$ & $u$ & $v$ & $r_{\max}^{\mathrm{fit}}/\sigma$ & $\Delta_{\mathrm{norm}}$ & $\epsilon_{\mathrm{tail}}$ (\%) \\
\hline
0.0025 & 1.0000 & -11.9874 &  0.4991 & 1.0000 & $+1.2596\times10^{-3}$ & $+0.8997$ \\
0.10   & 6.3646 &   2.2364 & -0.3844 & 0.7944 & $+3.9533\times10^{-3}$ & $+2.1963$ \\
0.20   & 3.8430 &   1.3872 & -0.0359 & 0.7503 & $+2.3466\times10^{-3}$ & $+1.1174$ \\
0.30   & 4.4488 &   2.8501 &  0.0547 & 0.7457 & $+2.3294\times10^{-3}$ & $+1.0128$ \\
0.35   & 4.4343 &   3.1938 &  0.0863 & 0.7414 & $+1.8672\times10^{-3}$ & $+0.7780$ \\
0.40   & 3.9380 &   3.0528 &  0.1901 & 0.7573 & $+1.1352\times10^{-3}$ & $+0.4204$ \\
0.45   & 6.1250 &   5.8139 &  0.1549 & 0.8496 & $+8.7728\times10^{-4}$ & $+0.2658$ \\
\hline\hline
\end{tabular}
\end{table*}

As shown in Fig.~\ref{fig:hv_fit_comb}, the contact-constrained Pad\'e approximation captures the overall shape of the numerical $H_V(r)$ across the investigated values of $\chi$. The agreement is particularly close over the main body of the distributions, with larger deviations in some low-probability tails. The relative tail-mass errors range from $0.27\%$ to $2.20\%$ (Table~\ref{table:hv_fit}). All discrepancies are positive, indicating a slight overestimation of the integrated tail probability, while their small magnitudes provide a consistency check on the approximation.

With the imposed restriction $\gamma\geq1$, the fitted approximations terminate at their effective support edges with either a finite nonzero slope ($\gamma=1$) or a horizontal tangent ($\gamma>1$), rather than an infinite-slope singularity. This termination behavior follows from the analytical structure of the ansatz. In particular, the $\gamma=1$ result for $\chi=0.0025$ characterizes the fitted surrogate near its prescribed cutoff, leaving the true thermodynamic edge exponent governing the asymptotic behavior of the ensemble's extreme-hole distribution undetermined.

We assessed the robustness of the approximation through configuration-level bootstrap resampling across all seven $\chi$ values and sensitivity tests of the parameter bounds at $\chi=0.0025$. The bootstrap refits yielded stable distributions and integrated tail probabilities, while relaxing the active bounds primarily affected the fitted cutoff and terminal behavior rather than the overall distribution (see Supplemental Material \cite{SM}).

For $\chi\geq0.10$, the fitted cutoffs vary nonmonotonically with $\chi$, whereas $\phi_{\max}$ decreases monotonically. This variation may reflect changes in the accessible local packing geometries as the stealthiness and minimum-separation constraints act together [Eqs.~(\ref{eq:10}) and (\ref{eq:11})] \cite{Kim2025}. In the low-$\chi$ polycrystalline regime, comparatively rare grain-boundary environments can generate extended tails beyond the void sizes characteristic of triangular grain interiors. This structural heterogeneity allows the bulk and extreme tail of $H_V(r)$ to evolve differently with increasing $\chi$.

%%%%%%%%%%%%%%%%%%%%%%%%%%%%
\subsection{Percolation and global topology}
\label{sec:percolation}

Figure~\ref{fig:packings_percolation} shows representative ultradense SHU disk packings and their corresponding percolation configurations for $N=4000$ at $\phi_{\max}$. The low-$\chi$ packings exhibit particularly strong connectivity through contacts between impenetrable cores. At $\chi=0.0025$, the polycrystalline structure consists of locally ordered grains separated by grain boundaries, while the $\chi=0.10$ packing exhibits a more disordered arrangement. In both cases, the finite-size median wrapping radius lies extremely close to the impenetrable-core radius, indicating that negligible additional penetrable-shell growth is required to establish connectivity. For $\chi\geq0.20$, finite shell thicknesses are required to establish wrapping. As $\chi$ increases and $\phi_{\max}$ decreases, the necessary shell thickness generally increases, while the percolating cluster coexists with smaller disconnected clusters and isolated particles. Thus, the representative configurations illustrate how global connectivity evolves as the packing becomes less dense and the population of contacting particles decreases.

\begin{figure}
    \centering

    \includegraphics[width=\columnwidth]{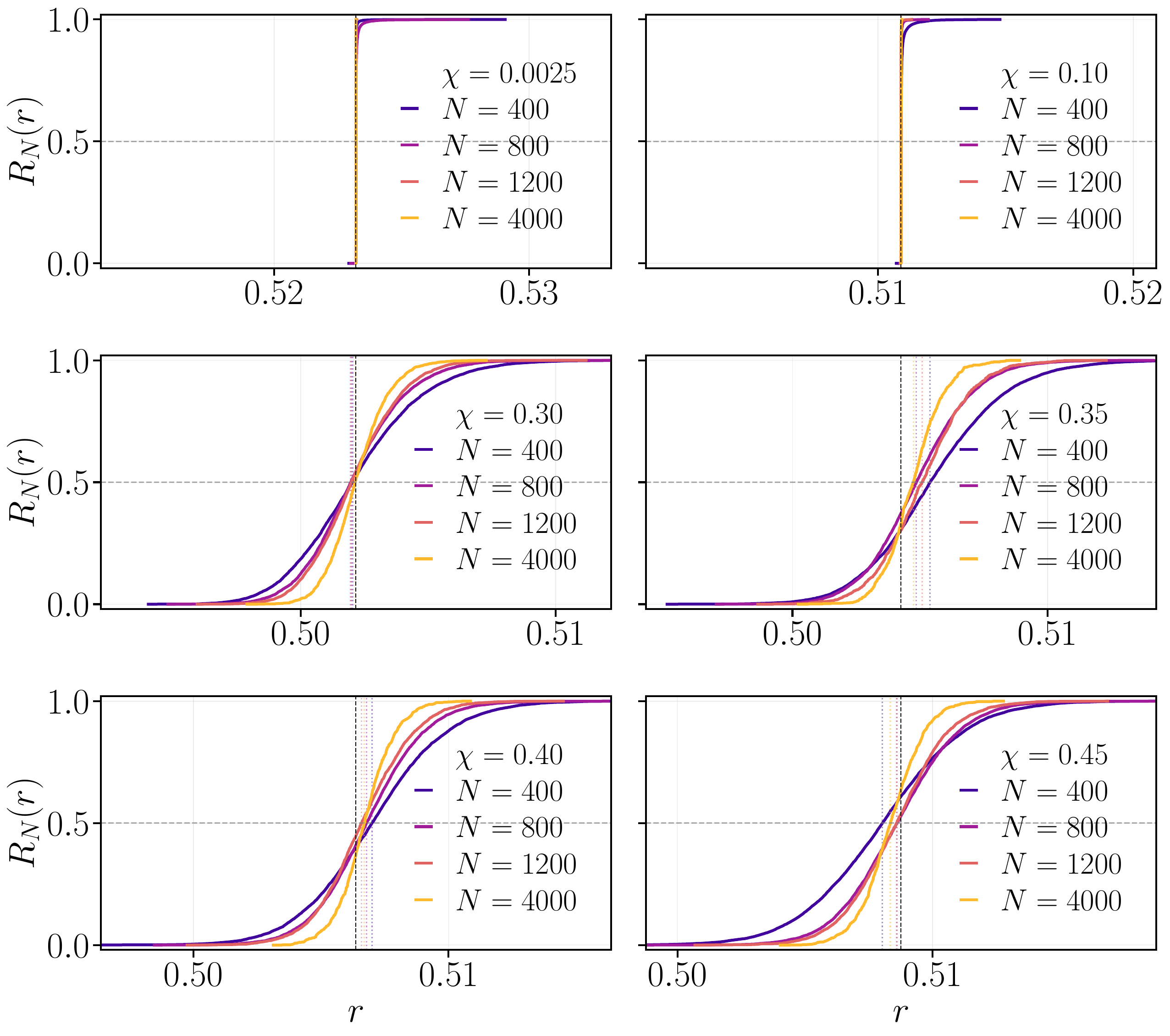}

    \caption{Cumulative directional wrapping probability $R_N(r)$ as a function of disk radius $r$ for ultradense SHU packings at different stealthiness parameters $\chi$, with system sizes $N=400$, $800$, $1200$, and $4000$. Panels are arranged in increasing order of $\chi$ from left to right and top to bottom. The horizontal dashed lines indicate $R_N(r)=0.50$, while the colored dotted vertical lines mark the corresponding finite-size median radii $r_c(N)$. The black dashed vertical lines indicate the extrapolated critical radii $r_c(\infty)$. The nearly abrupt transitions at $\chi=0.0025$ and $0.10$ reflect wrapping at or near the impenetrable-core radius, whereas the higher-$\chi$ ensembles exhibit smoother transitions that sharpen with increasing system size. The $\chi=0.20$ case is shown separately in the Supplemental Material \cite{SM}, where its finite-size scaling and the limitations of the corresponding critical-radius extrapolation are examined.
    }
    \label{fig:perc_cumulative}
\end{figure}

The cumulative directional wrapping probabilities $R_N(r)$ are shown in Fig.~\ref{fig:perc_cumulative} for $N=400$, $800$, $1200$, and $4000$. At $\chi=0.0025$ and $0.10$, the distributions rise almost discontinuously at radii very close to the corresponding impenetrable-core radii. The finite-size medians remain near $0.5232$ and $0.5109$, respectively, with transition widths of order $10^{-6}$--$10^{-5}$. These extremely narrow transitions are consistent with the contact-dominated connectivity observed in Fig.~\ref{fig:packings_percolation}. The corresponding effective exponents, $\nu_{\mathrm{eff}}=0.51$ and $0.37$, respectively, should therefore be regarded as empirical scaling exponents of the transition widths rather than reliable estimates of the critical exponent of a conventional continuous percolation transition.

\begin{figure}
    \centering

    \includegraphics[width=\columnwidth]{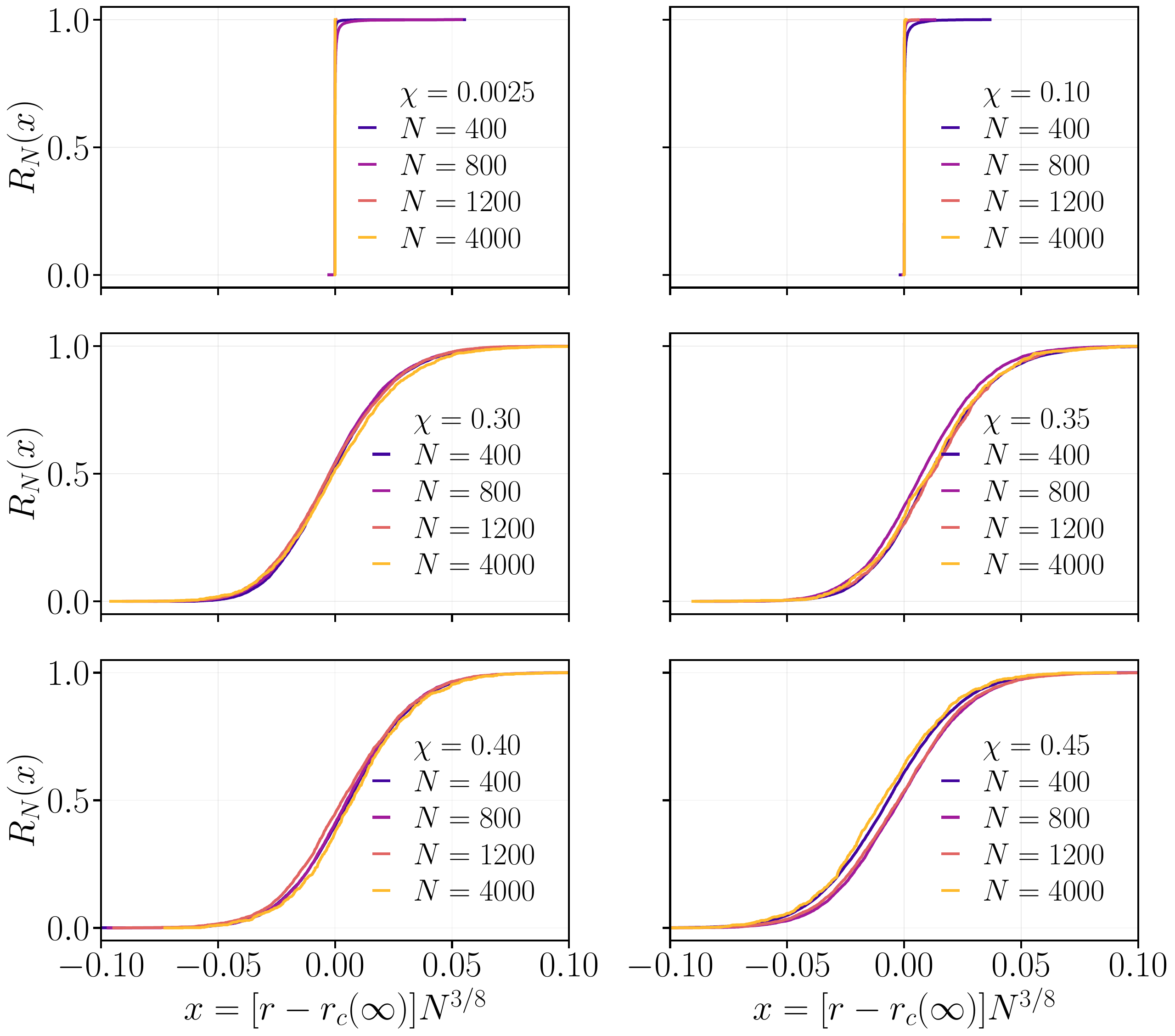}

    \caption{Finite-size scaling of the cumulative directional wrapping probability $R_N(x)$ for the same ultradense SHU ensembles and system sizes as in Fig.~\ref{fig:perc_cumulative}. The horizontal axis is rescaled as $x=[r-r_c(\infty)]N^{3/8}$, using the conventional two-dimensional percolation exponent $\nu=4/3$. The curves for $\chi=0.30$--$0.45$ exhibit approximate collapse, consistent with conventional two-dimensional percolation scaling. The sharply localized transitions at $\chi=0.0025$ and $0.10$ reflect contact-dominated connectivity and do not independently establish conventional critical scaling.} 
    \label{fig:perc_collapse}
\end{figure}

For $0.30\leq\chi\leq0.45$, the wrapping probabilities instead vary smoothly with $r$, and the transitions become sharper with increasing system size. Power-law fits of the transition widths yield $\nu_{\mathrm{eff}}=1.50$, $1.38$, $1.33$, and $1.31$ for $\chi=0.30$, $0.35$, $0.40$, and $0.45$, respectively. The results for $\chi\geq0.35$ are close to the conventional two-dimensional percolation exponent $\nu=4/3$. Correspondingly, the wrapping curves exhibit approximate data collapse when rescaled using $[r-r_c(\infty)]N^0.375$ (Fig.~\ref{fig:perc_collapse}). Reasonable collapse is also observed for $\chi=0.30$, despite the more pronounced deviation of its fitted exponent from $4/3$. These observations support conventional two-dimensional percolation scaling at higher $\chi$, subject to finite-size corrections. The $\chi=0.20$ case is omitted from this scaling analysis because a stable thermodynamic extrapolation could not be obtained (see Supplemental Material \cite{SM}).

\begin{table*}
\centering
\caption{Estimated critical percolation radii $r_c$ and critical volume fractions $\phi_c$ for 2D ultradense SHU disk packings at different stealthiness parameters $\chi$. The quantities $r_c(4000)$ are the finite-size median wrapping radii for $N=4000$, and $\phi_c(4000)$ are the corresponding critical volume fractions evaluated at these radii. For $\chi\geq0.30$, $r_c^{\mathrm{fit}}$ is obtained from linear fits of $r_c(N)$ against $\Delta r(N)$, whereas for $\chi\geq0.20$, $\phi_c^{\mathrm{fit}}$ is obtained from linear fits of $\phi_c(N)$ against $N^{-3/8}$. The uncertainties shown for the extrapolated estimates are ordinary least-squares standard errors of the fitted intercepts and do not account for possible corrections to finite-size scaling. At $\chi=0.0025$ and $0.10$, where percolation occurs at or near the impenetrable-core radius, extrapolated estimates are not reported. The critical-radius extrapolation at $\chi=0.20$ is likewise omitted because its scaling remains unresolved. Dashes denote estimates not reported, rather than missing finite-size measurements.}
\label{table:percolation}
\setlength{\tabcolsep}{10pt}
\begin{tabular}{c c c c c}
\hline\hline
$\chi$ &
$r_c(4000)$ &
$r_c^{\mathrm{fit}}$ &
$\phi_c(4000)$ &
$\phi_c^{\mathrm{fit}}$ \\
\hline
0.0025 & 0.5232 & ---                  & 0.8600 & --- \\
0.10   & 0.5109 & ---                  & 0.8200 & --- \\
0.20   & 0.5032 & ---                  & 0.7952 & $0.7963\pm0.0005$ \\
0.30   & 0.5021 & $0.5022\pm0.0002$   & 0.7908 & $0.7909\pm0.0004$ \\
0.35   & 0.5047 & $0.5043\pm0.0003$   & 0.7974 & $0.7960\pm0.0009$ \\
0.40   & 0.5067 & $0.5064\pm0.0003$   & 0.7997 & $0.7986\pm0.0007$ \\
0.45   & 0.5083 & $0.5088\pm0.0005$   & 0.7975 & $0.7987\pm0.0018$ \\
\hline\hline
\end{tabular}
\end{table*}

\begin{figure}[t]
\centering
\includegraphics[width=\columnwidth]{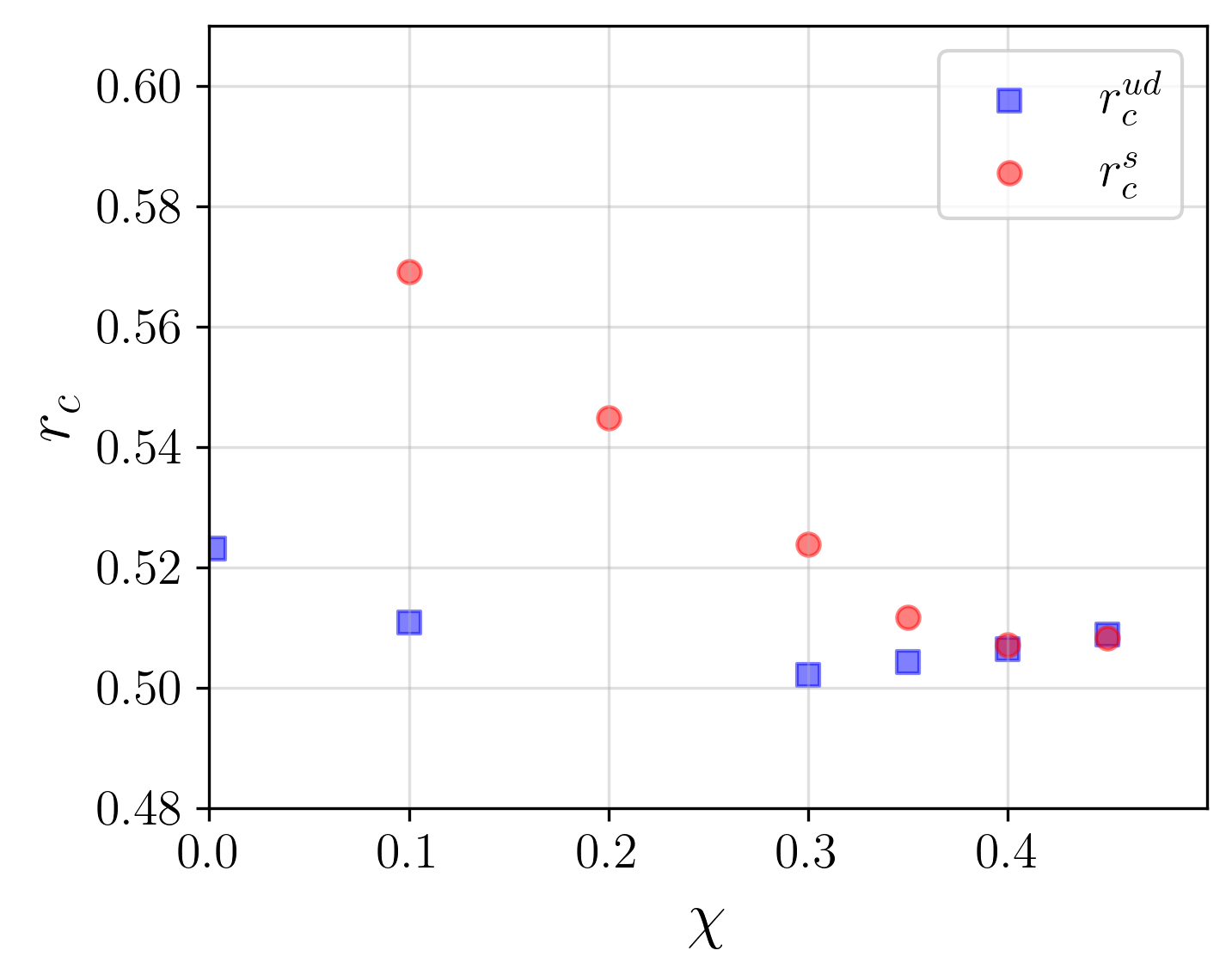}
\caption{Critical percolation radii $r_c$ as functions of the stealthiness parameter $\chi$ for two-dimensional ultradense SHU packings ($r_c^{ud}$, blue squares) and standard SHU systems ($r_c^{s}$, red circles) at unit number density. For $\chi\geq0.30$, the ultradense values are extrapolated intercepts from linear fits of $r_c(N)$ against the transition widths $\Delta r(N)$. At $\chi=0.0025$ and $0.10$, the $N=4000$ finite-size median wrapping radii are shown instead, since the transitions are nearly pinned to the impenetrable-core radii. The ultradense result at $\chi=0.20$ is omitted because a reliable critical-radius extrapolation could not be obtained. The standard SHU values are taken from Ref.~\cite{Zhang2016_transport}.}
\label{fig:percolation_r_c}
\end{figure}

The estimated critical radii are summarized in Table~\ref{table:percolation} and compared with those of standard SHU systems in Fig.~\ref{fig:percolation_r_c}. The directly evaluated finite-size medians $r_c(4000)$ decrease from $0.5232$ at $\chi=0.0025$ to $0.5021$ at $\chi=0.30$, before increasing to $0.5083$ at $\chi=0.45$. A similar nonmonotonic trend is observed in the extrapolated estimates for $\chi\geq0.30$, which increase from $0.5022$ to $0.5088$. The trend is consistent with the combined effects of decreasing impenetrable-core radii and increasing penetrable-shell thicknesses. The low-$\chi$ transitions remain nearly pinned to the core radii, while the extrapolated estimates at higher $\chi$ depend on the assumed finite-size scaling behavior and should be interpreted accordingly.

Figure~\ref{fig:percolation_r_c} also compares these results with the critical radii of standard SHU systems reported in \cite{Zhang2016_transport}. At lower $\chi$, the ultradense packings percolate at substantially smaller decoration radii. For example, at $\chi=0.10$, the critical radius is approximately $0.5109$ for the ultradense system, compared with $0.5692$ for the standard SHU system. This difference decreases with increasing $\chi$, with the corresponding radii taking values of $0.5022$ and $0.5238$ at $\chi=0.30$ and becoming nearly equal at $\chi=0.40$ and $0.45$. Whereas the reported critical radii of standard SHU systems predominantly decrease with increasing $\chi$ over the range considered, the ultradense packings exhibit a minimum followed by a gradual increase. This contrast demonstrates the influence of the short-range repulsive constraint on global connectivity, particularly in the low-$\chi$ regime where the resulting dense contact networks facilitate percolation. Complementary insights into percolation in standard SHU systems were provided by Wang \textit{et al.} \cite{Wang2026Networks}, who studied distance-dependent bond percolation on Delaunay networks, finding decreasing thresholds with increasing $\chi$ and critical behavior consistent with the conventional two-dimensional universality class.

\begin{figure}[t]
\centering
\includegraphics[width=\columnwidth]{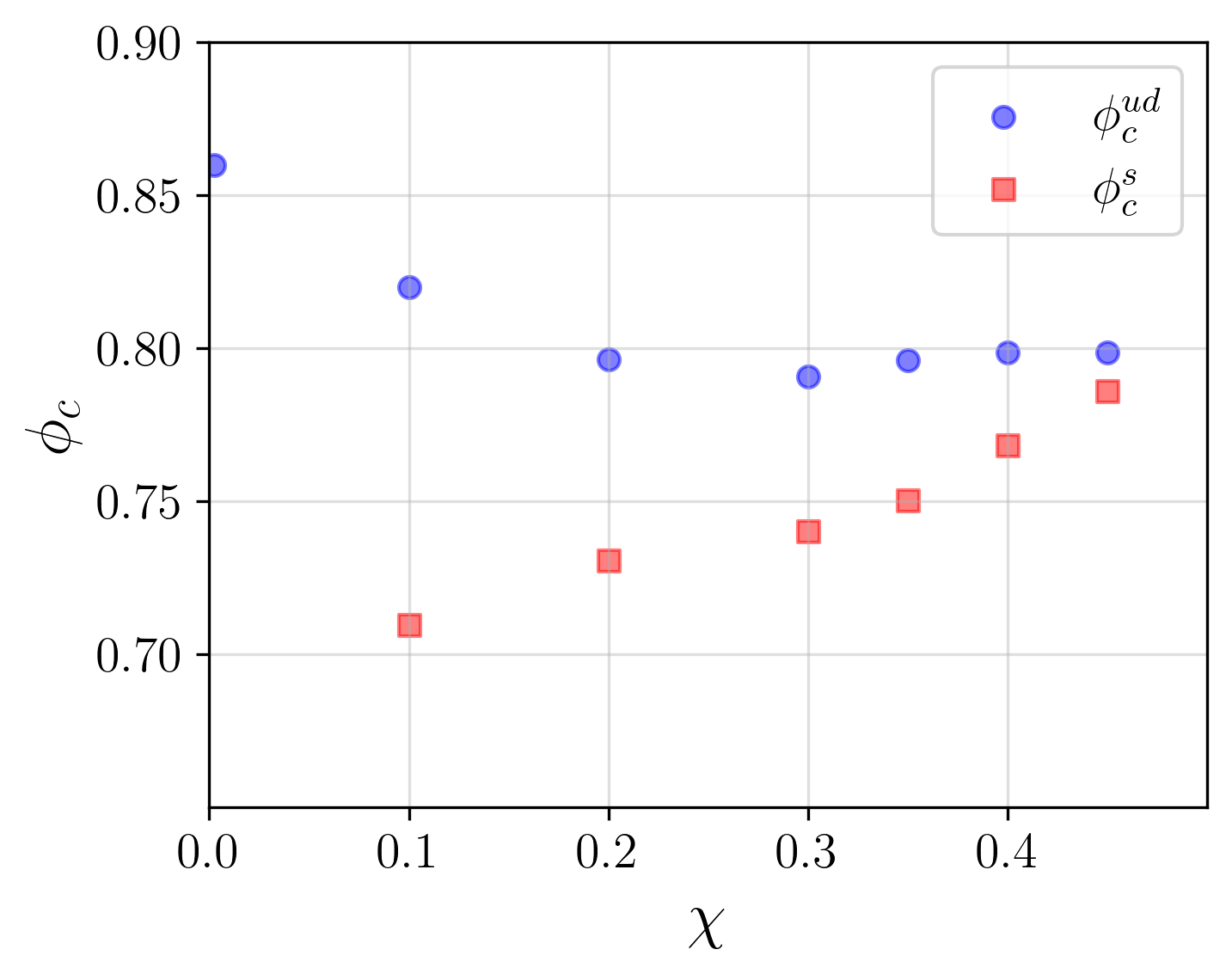}
\caption{Critical volume fractions $\phi_c$ as functions of the stealthiness parameter $\chi$ for two-dimensional ultradense SHU packings ($\phi_c^{ud}$, blue circles) and standard SHU systems ($\phi_c^{s}$, red squares) at unit number density. For $\chi\geq0.20$, the ultradense values are obtained from linear fits of $\phi_c(N)$ against $N^{-3/8}$, using the conventional two-dimensional percolation exponent $\nu=4/3$. At $\chi=0.0025$ and $0.10$, the direct $N=4000$ critical volume fractions are shown instead because the transitions are nearly pinned to the core radii. The extrapolated estimates at $\chi=0.20$, $0.30$, and $0.45$ should be interpreted cautiously owing to unresolved critical-radius scaling or weak systematic finite-size trends. The standard SHU results are taken from Ref.~\cite{Zhang2016_transport}. Unlike the increasing $\phi_c^{s}$ of standard SHU systems, $\phi_c^{ud}$ exhibits nonmonotonic behavior, with the difference between the systems decreasing at higher stealthiness.}
\label{fig:percolation_phi_c}
\end{figure}

The nearly core-pinned thresholds at $\chi=0.0025$ and $0.10$ are more appropriately characterized by their finite-size medians than by conventional smooth-transition scaling. For higher $\chi$, the available extrapolated intercepts provide estimates of the thermodynamic thresholds, but remain subject to uncertainties from finite-size corrections and the assumed scaling relations. They should therefore not be regarded as independently established thermodynamic limits.

We further characterize percolation through the critical volume fraction $\phi_c$, calculated from the union of the decorated disks at the finite-size median wrapping radius. Table~\ref{table:percolation} reports the direct $N=4000$ values alongside the available extrapolated estimates. At $\chi=0.0025$ and $0.10$, $\phi_c(4000)$ is essentially equal to the corresponding maximum core packing fraction, $\phi_{\max}=0.86$ and $0.82$, respectively, consistent with wrapping at or near the impenetrable-core radius. For higher $\chi$, $\phi_c(4000)$ reaches approximately $0.791$ at $\chi=0.30$ and subsequently remains near $0.80$ for $\chi=0.35$--$0.45$. This behavior is nonmonotonic, in contrast to the monotonic decrease of $\phi_{\max}$ with increasing $\chi$.

The additional penetrable-shell thickness required to establish connectivity, $\delta r(4000)=r_c(4000)-\sigma/2$, increases from approximately $0.0071$ at $\chi=0.30$ to $0.0465$ at $\chi=0.45$. Correspondingly, the additional critical volume fraction, $\Delta\phi(4000)=\phi_c(4000)-\phi_{\max}$, increases from approximately $0.021$ to $0.128$ over the same interval. Thus, although the maximum core packing fraction decreases from $0.77$ to $0.67$, the critical volume fraction remains near $0.80$. The additional coverage provided by the penetrable shells therefore compensates for the reduction in core packing fraction, illustrating how the critical radius and volume fraction provide complementary measures of global connectivity.

The finite-size extrapolations of $\phi_c(N)$ are less conclusive than the direct numerical measurements. Although the volume fractions vary relatively little with system size, they do not consistently follow the assumed $N^{-3/8}$ scaling form. In particular, the fits at $\chi=0.30$ and $0.45$ exhibit weak systematic trends, with $R^2=0.28$ and $0.13$, respectively. At $\chi=0.0025$ and $0.10$, the negligible size dependence makes extrapolation unnecessary. Despite a higher $R^2$ at $\chi=0.20$, the unresolved scaling of its critical radius limits the thermodynamic interpretation. We therefore regard the fitted intercepts as tentative and emphasize the directly evaluated $\phi_c(4000)$ values, whose weak size dependence supports the observed variation with $\chi$ without establishing precise thermodynamic limits.

%%%%%%%%%%%%%%%%%%%%%%%%%%%%%%%%%%%%%%%%%%%%%%%%%
\section{Conclusions}
\label{sec:conclusions}

We have characterized the void-space statistics and continuum percolation properties of two-dimensional ultradense SHU disk packings at their reported maximum packing fractions. The void nearest-neighbor distributions exhibit exact hard-core behavior, contact-associated features, and, at low $\chi$, signatures of heterogeneous polycrystalline environments. We introduced a contact-continuous Pad\'e-type approximation that captures the overall distribution across the investigated ensembles, with small integrated probability discrepancies but larger deviations in some extreme tails. The fitted support cutoffs characterize the analytical surrogate rather than the thermodynamic maximum-hole radius.

The percolation results reveal corresponding changes in global connectivity. At $\chi=0.0025$ and $0.10$, wrapping occurs at or near the impenetrable-core radius, whereas higher-$\chi$ packings require finite penetrable shells. For $\chi=0.35$--$0.45$, the transition widths are consistent with conventional two-dimensional percolation scaling over the system sizes studied. The estimated critical radius varies nonmonotonically with $\chi$ and is substantially smaller than that of standard SHU systems at low stealthiness. Meanwhile, the critical volume fraction remains near $0.80$ at higher $\chi$, despite decreasing core packing fractions. Although these findings connect local packing geometry to global connectivity, precise thermodynamic thresholds and extreme-hole statistics remain to be established.

%%%%%%%%%%%%%%%%%%%%%%%%%%%%%%%%%%
\begin{acknowledgments}
The authors thank Jaeuk Kim and Murray Skolnick for helpful discussions. This work was supported by the Army Research Office under Cooperative Agreement No. W911NF-22-2-0103.
\end{acknowledgments}
%%%%%%%%%%%%%%%%%%%%%%%%%%%%%%%%%%
\appendix
\section{Pair correlation functions}

\begin{figure}
\centering
\includegraphics[width=\columnwidth]{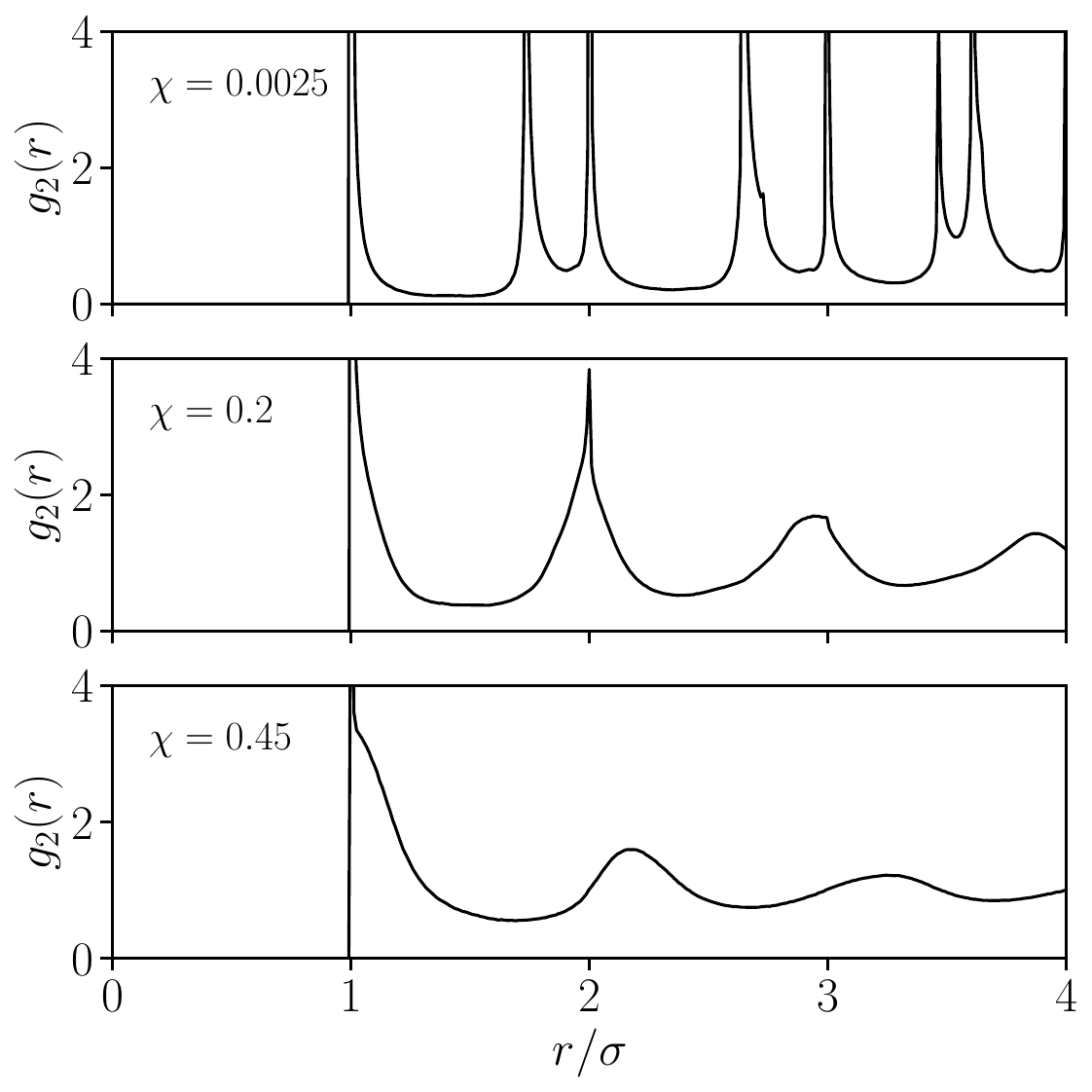}
\caption{Pair correlation functions $g_2(r)$ for 2D ultradense SHU ground-state packings at \(\phi_{\max}\), with \(N=400\) and \(\chi=0.0025\), \(0.20\), and \(0.45\).}
\label{AP_fig:g2}
\end{figure}

The pair correlation functions $g_2(r)$ used to evaluate the upper and lower bounds on $H_V(r)$ from Eqs.~(\ref{eq:27}) and~(\ref{eq:28}) are shown in Fig.~\ref{AP_fig:g2} for 2D ultradense SHU ground-state packings at $\phi_{\max}$, with $N=400$ and $\chi=0.0025$, $0.20$, and $0.45$. The corresponding bounds are presented in Fig.~\ref{fig:hv_bounds}.

%%%%%%%%%%%%%%%%%%%%%%%%%%%%
\nocite{*}
\bibliography{ref}
\end{document}